\documentclass{aa}  

\usepackage{graphicx}
\usepackage{txfonts}
\usepackage{hyperref}
\usepackage{booktabs}
\usepackage{amsmath}
\usepackage{amssymb}
\usepackage{siunitx}
\usepackage{xcolor}
\begin{document} 

   \title{Joint multi-messenger inference of double white dwarfs with LISA}

   \author{N. Kunert
          \inst{1, 2}
          \and
          A.W. Criswell\inst{3, 4}
          \and
          A. Lamberts\inst{1, 2} 
          \and
          A. Perego\inst{2}
          }

   \institute{Université Côte d’Azur, Observatoire de la Côte d’Azur, Laboratoire Lagrange,                        CNRS, Bd de l’Observatoire, 06300 Nice, France\\
              \email{nina.kunert@oca.eu}
        \and 
            Université Côte d’Azur, Observatoire de la Côte d’Azur, Laboratoire Artemis, CNRS, Bd de l’Observatoire, 06300 Nice, France
        \and 
             Dept. of Physics and Astronomy, Vanderbilt University, 2201 West End Ave, Nashville, 37235, TN, USA
        \and
             Department of Life and Physical Sciences, Fisk University, 1000 17th Avenue N., Nashville, 37208, TN, USA\\
             }


  \abstract
   {Double white dwarfs are persistent multi-messenger sources, emitting millihertz gravitational waves (GWs) detectable by the Laser Interferometer Space Antenna (LISA), while their light curves can show eclipses and out-of-eclipse modulations. Both signals share a common orbital clock, yet they have been analyzed separately.}
   {We investigate how the two messengers complement each other in constraining binary properties.}
   {We present a joint Bayesian framework that models both signals using a single set of physical parameters and a shared, evolving orbital phase. We apply it to simulated observations of four known binaries with different photometric signatures and GW signal-to-noise ratios.}
   {Joint inference improves constraints on chirp mass and distance for all four binaries, with a gain that depends on photometric baseline and  signatures. With one year of photometry, the joint analysis measures the chirp mass of the totally eclipsing system to $0.2\,\%$, a factor of $2.4$ more precise than an independent combination of the two messengers, owing to their shared orbital clock. For the non-eclipsing binary, neither messenger constrains the chirp mass, inclination, and distance. Only joint inference does, up to three times tighter than either alone. For an eclipsing source below LISA's detection threshold, joint inference reduces chirp-mass uncertainty from $10$ to $6\,\%$, suggesting that electromagnetic counterparts could enable parameter estimation for sub-threshold binaries. For a binary with two hot components, the GW distance breaks the temperature-distance degeneracy of single-band photometry without mass-radius relations, constraining the distance to $1.6\,\%$ and the temperatures to $5$--$6\,\%$.
   }
   {Our framework shows how photometric strategy shapes joint precision and guides LISA follow-up, highlighting the value of combining GW and electromagnetic data to characterize compact binaries.}

   \keywords{white dwarfs -- eclipsing binaries -- gravitational waves -- multi-messenger}
  
   \maketitle

\section{Introduction}\label{sec:introduction}

Double white dwarfs (DWDs) emit persistently in both GWs and light. A detached DWD on a circular orbit radiates GWs continuously at twice the orbital frequency, and, since white dwarfs (WDs) are self-luminous, the binary radiates at electromagnetic (EM) wavelengths as well. Systems with orbital periods of minutes to an hour emit GWs in the LISA millihertz band \citep{LISA:2024hlh}. Below a few millihertz, i.e. for periods longer than about $10$--$20$~minutes, the unresolved Galactic foreground dominates, so only the shortest-period or nearest of them are resolved individually. Since their EM emission is modulated on the same orbital period, they are persistent multi-messenger sources. The nearest and brightest of them are accessible to both messengers at once, and remain so over the inspiral time, far longer than any observing campaign. Because both signals are driven by the same orbital motion, the two messengers share a single clock. The GW phase and the eclipse timing both follow from the orbital phase, and drift together as the orbit decays.\\
Galactic DWDs are expected to be the most numerous GW sources in the millihertz band, with population synthesis predicting $\mathcal{O}(10^7)$ systems \citep{Nelemans2001a, Nelemans2001b, Nelemans2001c, Breivik_2019lmt, Korol2022}. Most systems will stay unresolved and superpose into a Galactic foreground \citep{Nelemans:2009hy}, while tens of thousands of the tightest binaries will be resolved individually \citep{Ruiter_2007xx, Nissanke_2012eh, Korol2017, Lamberts2019}. Only a small fraction of this population is bright enough for detailed EM characterization, and it is the overlap between the EM-detectable and GW-resolvable samples that defines the multi-messenger population \citep{Littenberg:2012vs}.\\
Forecasts based on binary population synthesis give of order a few hundred detections with Gaia and a thousand with the Legacy Survey of Space and Time (LSST) \citep{Korol2017}, though such estimates carry significant model dependence, with observationally driven populations differing from population synthesis forecasts by factors of a few \citep{Korol2022}. Color selection in deep multi-band photometry can isolate far larger samples of LISA candidates, but these still require follow-up before individual systems can be characterized \citep{Perego:2025aak}. Some binaries are already known well in advance before LISA launches. These known binaries \citep{Stroeer:2006rx, Kupfer2018, Kupfer:2023nqx, Littenberg:2024bso} provide guaranteed early detections for validating and calibrating the instrument \citep{Littenberg2018, Savalle:2022xpv}.\\
A growing sample of ultra-short-period detached DWDs is known and presents a range of photometric signatures. Some of them are deeply eclipsing and show strong irradiation, as in ZTF~J1539+5027 at $6.9$~min \citep{Burdge:2019hgl} and ZTF~J0538+1953 at $14.4$~min \citep{Burdge:2020end}. Others eclipse without pronounced irradiation, such as SDSS~J0651+2844 at $12.8$~min \citep{Brown2011, Hermes2012} and ZTF~J2243+5242 at $8.8$~min \citep{Burdge2020_ZTFJ2243}. A further class comprises non-eclipsing systems, where tidal distortion produces ellipsoidal modulation in the light curve, as in the $20.6$~min PTF~J0533+0209. Since eclipses require a nearly edge-on orbit, such systems are expected to be more numerous \citep{Burdge:2019ron}.\\
A light curve modulated on the orbit measures the orbital period. Eclipses also constrain the inclination and the stellar radii relative to the orbital separation. With mass-radius relations, these yield model-dependent masses, which spectroscopy can further tighten \citep{Burdge:2020end}. Ellipsoidal modulation constrains only a degenerate combination of radius, mass ratio and inclination. Model-independent masses require measurements of radial velocities or the orbital decay. The GW signal contributes complementary information. It measures the GW frequency and, for sufficiently chirping systems, its derivative, which sets the chirp mass, a combination of the two component masses. The distance and inclination enter through the amplitude and polarization \citep{Cornish:2007if}. The GW signal alone is insensitive to stellar radii and temperatures, and depends on the component masses only through the chirp mass. In contrast, both messengers directly measure the orbital frequency and its evolution, which is what allows the two data sets to be tied to a shared orbital clock. 
The value of combining the two messengers has long been recognized. \citet{Shah2012} and \citet{Shah2013} showed that EM measurements sharpen the recovery of GW parameters, with knowledge of the sky position reducing GW parameter uncertainties by up to a factor of two, and \citet{Shah2014b} quantified the resulting constraints on the individual masses, chirp mass, and distance. Subsequent studies incorporated EM information into the GW analysis. For ZTF~J1539+5027, \citet{Littenberg:2019mob} showed that LISA data improve the EM measurements of the inclination and distance, with EM constraints on the frequency evolution entering as priors.  \citet{Finch:2022prg} examined in a Bayesian framework what GW observations of the known verification binaries deliver in this setting. 
\citet{Johnson:2021grx} approached the problem from the opposite direction, presenting a Bayesian pipeline in which LISA parameter estimates are used as priors on a subsequent EM analysis. As noted by \citet{Littenberg:2019mob}, a joint analysis of both data sets is needed to exploit the full information of the two messengers.\\
Instead of analyzing the two data sets sequentially, we present a joint Bayesian treatment that describes both data sets with a single set of parameters so that the shared quantities are constrained once and consistently. Both signals are generated by the same orbital motion, and are therefore tied to a common orbital clock. We validate our joint Bayesian model on simulated binaries with distinct EM signatures and GW signal-to-noise-ratios (SNRs) and quantify what is gained by analyzing them jointly. In this study, we focus on detached DWDs, whose orbital evolution is driven by GW emission alone. We further assume that the GW source and its EM counterpart have already been identified for the same binary, and hence analyze a single source in isolation. This is an idealization, since in real LISA data the signals of many Galactic binaries overlap and must be separated before an individual source can be characterized.
The paper is organized as follows. Section~\ref{sec:methods} sets out the joint Bayesian multi-messenger inference framework, Sec.~\ref{sec:simdata} describes the simulated data, and Sec.~\ref{sec:results} presents the results. We discuss our findings in Sec.~\ref{sec:discssion} and summarize our conclusions in Sec.~\ref{sec:conclusion}.

\section{Joint multi-messenger inference}\label{sec:methods}

We perform joint Bayesian inference on simulated detached DWD binaries, using both their time-domain light curve and the nearly monochromatic GW signal they emit in the LISA band, i.e., a signal whose frequency changes only slightly over the observation. In our framework, a binary is described by a single shared parameter vector, from which both the light curve and the GW signal are modeled so that the two messengers are fit jointly. Since both constrain a common set of physical parameters, this joint treatment retains the full covariance between EM and GW constraints and yields a single parameter estimate for the binary system. In the following, we describe the Bayesian statistical approach in Subsec.~\ref{sec:stats} which makes use of the two forward models, the GW model in Subsec.~\ref{sec:gw} and the EM light curve model in Subsec.~\ref{sec:em}. Subsequently, we specify the shared parametrization and the coupling between the two models in Subsec.~\ref{sec:joint}. 

\subsection{Bayesian statistics}\label{sec:stats}

The posterior probability distribution of the model parameters $\boldsymbol{\theta}$, given the data $\boldsymbol{d}$ and a model $\mathcal{H}$, follows from Bayes' theorem,

\begin{equation}\label{eq:bayes}
    p(\boldsymbol{\theta}|d, \mathcal{H}) =
    \frac{p(d|\boldsymbol{\theta}, \mathcal{H})\,p(\boldsymbol{\theta}|\mathcal{H})}
         {p(d|\mathcal{H})}
    \equiv
    \frac{\mathcal{L}(d|\boldsymbol{\theta})\,\pi(\boldsymbol{\theta})}
         {\mathcal{Z}},
\end{equation}

where $\mathcal{L}(\boldsymbol{d}|\boldsymbol{\theta}, \mathcal{H})$ is the
likelihood, $\pi(\boldsymbol{\theta})$ the prior, and
$\mathcal{Z}$ the evidence. The likelihood compares the observed data with the prediction of a model for a given choice of parameters. Here, two forward models describe the same binary, the GW model (Sec.~\ref{sec:gw}) and the EM light curve model (Sec.~\ref{sec:em}), and their combination into a single joint likelihood over a shared parameter vector is derived in Sec.~\ref{sec:joint}.

\subsection{Gravitational-wave model and likelihood}\label{sec:gw}

\paragraph{Waveform and LISA response:} We model the GW signal of the detached DWD, a nearly monochromatic Galactic binary in the LISA band, with the fast waveform generator \textsc{GBGPU} \citep{Cornish:2007if, Robson:2018svj, Katz:2022izt, GBGPU_software}. The GW strain $h$ of this model is parametrized by the strain amplitude $\mathcal{A}$, the GW frequency $f_0$ and its first two time derivatives ($\dot{f}, \ddot{f}$), the initial phase $ \Phi_0$, the inclination $\iota$, the polarization angle $\psi$, and the ecliptic sky coordinates ($\lambda$, $\beta$). In our analysis, only ($\psi,\, \lambda,\, \beta $) are sampled as GW-specific parameters by setting a prior, since the light curve does not depend on them. The remaining quantities are computed from the shared physical parameters, ensuring that the GW and EM models are driven by the same description of the binary. 

We assume a circular orbit, i.e. zero eccentricity. The frequency and its derivatives then follow from the orbital period $P$ and chirp mass $\mathcal{M}_c$. With $f_0 = 2/P$, the general-relativistic (GR) frequency evolution \citep{Peters1964}, assuming GW-driven decay (see Sec.~\ref{sec:discssion}) is 

\begin{equation}\label{eq:fdot}
\dot f = \frac{96}{5}\,\pi^{8/3}
\left(\frac{G\mathcal{M}_c}{c^3}\right)^{5/3} f_0^{11/3},
\end{equation}

where $c$ and $G$ refer to the speed of light and the gravitational constant, respectively. The second GW frequency derivative is fixed via its GR relation $\ddot{f} = \frac{11}{3} \dot{f}^2/f_0$. The intrinsic strain amplitude is set by the chirp mass and luminosity distance $d_L$, given as

\begin{equation}\label{eq:amp}
\mathcal{A} = \frac{2\,(G\mathcal{M}_c)^{5/3}(\pi f_0)^{2/3}}{c^4\,d_L}.
\end{equation}

The chirp mass is defined from the component masses $m_1$ and $m_2$ as $\mathcal{M}_c = (m_1 m_2)^{3/5}/(m_1 +m_2)^{1/5}$ and is the mass combination the GW signal constrains. We sample the chirp mass and mass ratio $q=m_2/m_1$, from which the individual component masses $m_1$ and $m_2$ are derived. Their connection to the stellar radii through the mass-radius relation enters the EM model and is described in Sec.~\ref{sec:em}.

The GW phase evolves as 

\begin{equation}\label{eq:phase_evol}
    \Phi(t) = \Phi_0 + 2\pi\left(f_0 t + \tfrac{1}{2}\dot{f}\,t^2  \right),
\end{equation}

for a slowly-chirping binary \citep{Cornish:2007if} and is not an independent parameter but is tied to the EM eclipse timing (see Sec.~\ref{sec:joint}). 

We generate the binary's response in the noise-orthogonal time-delay interferometry (TDI) $A$ and $E$ channels with \textsc{GBGPU}, omitting the $T$ channel, which carries negligible GW signal well below the LISA transfer frequency. The LISA response includes the signal modulation imprinted by the motion of the LISA constellation and is evaluated over an observation time $T_{\rm obs}$. The resulting frequency-domain waveform model $h_X(\boldsymbol{\theta}_{\mathrm{GW}})$ in each channel ($X \in \{ A, E\}$) is restricted to a narrow band around the GW frequency $f_0$ for efficiency. 

\paragraph{GW likelihood and noise model:} 

The logarithmic GW likelihood takes the standard Gaussian form

\begin{equation}\label{eq:gw_like}
\ln\mathcal{L}_{\mathrm{GW}} = -\frac{1}{2}
\big\langle d - h(\boldsymbol{\theta}_{\mathrm{GW}})\,\big|\,d - h(\boldsymbol{\theta}_{\mathrm{GW}})\big\rangle
\end{equation}

where $d$ is the data, $h(\boldsymbol{\theta}_{\mathrm{GW}})$ the model response, and the noise-weighted inner product summed over the $A$ and $E$ channels is 

\begin{equation}\label{eq:inner}
\langle a|b\rangle = 4\,\mathrm{Re}
\sum_{X\in\{A,E\}} \int \frac{\tilde a_X^*(f)\,\tilde b_X(f)}{S_X(f)}\,\mathrm{d}f ,
\end{equation}

with $\tilde{a}$ denoting the Fourier transform. Here $S_X(f)$ is the one-sided noise power spectral density (PSD) of channel $X$. It combines the LISA instrumental noise model \textsc{SciRDv1} \citep{LISASciRD2018, Babak2021}, $S_X^{\rm inst}(f)$, with the foreground of the unresolved Galactic binaries, 

\begin{equation}\label{eq:psd_total}
    S_X(f) = S_X^{\rm inst}(f) \Bigl[ 1 + \frac{S_c(f)}{S_n(f)} \Bigr].
\end{equation}

\noindent
For the Galactic foreground, we adopt the fit of \citet{Robson:2018ifk}, 

\begin{equation}\label{eq:sc}
    S_c(f) = A\,f^{-7/3}\,e^{-f^{\alpha} + \beta f \sin(\kappa f)}\left[1 + \tanh\!\big(\gamma\,(f_k - f)\big)\right],
\end{equation}

with $A = 9\times10^{-45}$ and the coefficients $(\alpha, \beta, \kappa, \gamma, f_k)$ tabulated for $T_{\rm obs} = 0.5$, $1$, $2$ and $4$~yr (cf.~Table~1 in \citet{Robson:2018ifk}). Both $S_c$ and $S_n$ are given as sensitivities, i.e., as noise PSDs divided by their sky-averaged detector response. Their ratio $S_c/S_n$ is the ratio of foreground to instrumental noise in the detector, independent of response. Equation~(\ref{eq:psd_total}) raises the TDI noise by this ratio, so that the optimal SNR of a source at $f_0$ decreases by $[S_n(f_0)/(S_n(f_0)+S_c(f_0))]^{1/2}$. The Gaussian likelihood in Eq.~(\ref{eq:gw_like}) assumes the total noise to be stationary and Gaussian with a known PSD. We thus neglect the annual modulation of the foreground caused by the orbit of the LISA constellation. 

\subsection{Electromagnetic light curve model and likelihood}\label{sec:em}

We use a single EM forward model, which predicts the calibrated in-band flux density of the binary as the product of a reference flux density and a normalized light curve, 

\begin{equation}\label{eq:Fcal}
    F_{\nu}(t) = F_{\nu, 0} f(t).
\end{equation}

Here the subscript $\nu$ denotes a flux density per unit frequency, evaluated at $\nu = c/\lambda_{\rm obs}$, where $\lambda_{\rm obs}$ is the effective wavelength of the observing band. The reference flux density $F_{\nu, 0}$ is the combined flux of the two uneclipsed, unirradiated stars. It sets the absolute brightness and is the only place where the distance enters. The normalized light curve $f(t)$ is dimensionless and carries all the time dependence. For calibrated photometry, we fit the full model defined in Eq.~(\ref{eq:Fcal}), whereas normalized photometry corresponds to fitting $f(t)$ alone.

Approximating each WD as a blackbody, the reference flux density of star $j \in \{1,2\}$ and of the system are 

\begin{equation}\label{eq:F0}
    F_{\nu,0,j} = \pi\,\eta_j \left(\frac{R_j}{d}\right)^{2} B_\nu(T_j)\;10^{-0.4A_\lambda}, \qquad
    F_{\nu,0} = \sum_{j=1}^{2} F_{\nu,0,j},
\end{equation}

where $B_\nu$ is the Planck function evaluated at an effective temperature $T_j$ of star $j$, $R_j$ refers to the radius of star $j$, $d$ to the distance, and $A_\lambda$ is the dust extinction. The factor $\eta_j$ accounts for deviations of the WD surface brightness from the blackbody approximation at the same effective temperature $T_j$. We adopt $\eta_1 = \eta_2 = 1$, i.e., pure blackbody emission \citep{Burdge2020_ZTFJ2243}. Since injection and recovery use the same model in our study, this choice does not affect the inference test itself. For applications to real data, $\eta_j$ should instead be calibrated using WD atmosphere models in the corresponding band. The in-band flux fractions 

\begin{equation}\label{eq:weights}
     w_j = \frac{F_{\nu,0,j}}{F_{\nu,0}}, \qquad w_1 + w_2 = 1,
\end{equation}

weight the contribution of each star to the eclipses and to the out-of-eclipse modulations. Distance and extinction cancel in Eq.~(\ref{eq:weights}), so $f(t)$ is independent of them, and the distance enters the EM model only through $F_{\nu,0} \propto d^{-2}$.

Following the standard decomposition of compact-binary light curves \citep{FaiglerMazeh_2011, Shporer2017}, the normalized light curve $f(t)$ is given as the sum of a flat baseline, the eclipses, and three out-of-eclipse modulations, 

\begin{equation}\label{eq:flux_composition}
    f(t) = 1 - f_{\mathrm{ecl},1}(t) - f_{\mathrm{ecl},2}(t)
    + f_{\mathrm{EV}}(t) + f_{\mathrm{DB}}(t)
    + f_{\mathrm{RF}}(t). 
\end{equation}

Here, $f_{\mathrm{ecl},1}$ and $f_{\mathrm{ecl},2}$ are the primary and secondary eclipses, and $f_{\rm EV}$, $f_{\rm DB}$, and $f_{\mathrm{RF}}$ refer to ellipsoidal-variation (EV), Doppler-beaming (DB), and reflection modulations (RF).

Throughout this section, $t$ denotes the photometric observation time. The orbital phase $\phi(t)$ is evolving with time and is defined such that $\phi(t_0)=0$ at the reference primary conjunction. All light curve components in Eq.~(\ref{eq:flux_composition}) are therefore expressed as functions of time. Both the eclipse and out-of-eclipse terms depend on time through the orbital phase $\phi(t)$ and through the epoch-dependent orbital separation $a(t)$. We assume adiabatic inspiral, i.e., the orbit shrinks slowly compared to the orbital period, so that the binary remains on a circular Keplerian orbit at all times and its period changes negligibly within a single orbit. The orbital timing model used to evaluate $\phi(t)$ and the separation $a(t)$ is specified in Sec.~\ref{sec:joint}. Each physical contribution is described in the following.

\paragraph{Eclipses:} The two eclipses are computed with the differentiable limb-darkened occultation model of \textsc{jaxoplanet}, which implements the polynomial limb-darkening formalism of \citet{Agol_2020}. The occultation model takes three inputs which are the limb-darkening coefficients $u$, the ratio $r$ of the radius $R_1$ of the primary\footnote{In our study, we define the primary as the more massive component.} and the radius $R_2$ of the secondary, and the impact parameter $b$. Only the limb-darkening coefficients are fixed during the sampling, whereas the radius ratio and the impact parameter are derived from the physical parameters of the binary. The two radii follow from the component masses and effective temperatures through the WD mass-radius relation, setting $r=R_2/R_1$, which is the only quantity through which $R_2$ enters the occultation. 

The impact parameter is the sky-projected center-to-center separation of the two stars in units of $R_1$. It combines the orbital phase $\phi(t)$, with $\phi = 0$ at primary mid-eclipse, and inclination with the scaled separation $a(t)/R_1$,

\begin{equation}\label{eq:impact_param}
    b (t) = \left[\sin^2\phi(t) + \cos^2 \iota\,\cos^2\phi(t)\right]^{1/2}\,\frac{a(t)}{R_1},
\end{equation}

The phase $\phi(t)$ accounts for the changing orbital period, while $a(t)$ accounts for the slow shrinkage of the orbit. Their explicit construction is given in Sec.~\ref{sec:joint}. The separation follows from Kepler's third law and $R_1$ from the assumed mass-radius relation. For the secondary eclipse, the occultation is equivalently evaluated in units of $R_2$. 

The relative depth of the two eclipses is set by the in-band flux ratio of the two stars. Approximating each WD as a blackbody, the flux ratio at the observing wavelength is 

\begin{equation}\label{eq:flux_ratio}
    \frac{F_{\nu,0,2}}{F_{\nu,0,1}} = \frac{\eta_2}{\eta_1}\,r^2\,\frac{e^{x_1}-1}{e^{x_2}-1},
    \qquad x_j = \frac{hc}{k_{\mathrm{B}}\,T_j\,\lambda_{\mathrm{obs}}},
\end{equation}

where $h$ and $k_B$ refer to the Planck and Boltzmann constant, respectively. The eclipses depend on the stellar radii through the radius ratio $r$, the scaled separation $a(t)/R_1$ in the impact parameter, and through the factor $r^2$ in the flux ratio in Eq.~(\ref{eq:flux_ratio}). The radii in turn follow from the assumed mass-radius relation adopted for the two WDs, which we describe next. 

\paragraph{Mass-radius relations:} The stellar radii $R_1$ and $R_2$ are not sampled independently but are derived from the component masses through theoretical WD mass-radius relations. This connection is what allows the EM light curve to constrain component masses, and thereby the mass ratio that the GW signal alone cannot resolve. Each binary component is assigned a relation matching its core composition. For carbon-oxygen (CO) core components, we employ the low-metallicity DA sequences of \citet{Althaus_2015}, while for helium (He) core components, we use the extremely-low-mass sequence of \citet{Althaus_2013}. The grids cover only a limited mass range, $[0.506, 0.826]\,M_\odot$ (CO) and $[0.155, 0.435]\,M_\odot$ (He). We therefore restrict the component masses to these ranges in the prior, and samples of $(\mathcal{M}_c, q)$ that imply masses outside them are rejected.

During the sampling we interpolate each grid linearly in mass and $\log T$ along the cooling branch of each sequence for the radius $R_j = R(m_j, T_j)$. Samples outside the grid are rejected. The effective temperatures are free parameters of the sampling and the component masses follow from $(\mathcal{M}_c, q)$, so that the temperatures $T_j$ enter the eclipse geometry directly. The primary grid additionally carries a metallicity dimension, computed for $Z = 3\times10^{-5}$,
$10^{-4}$ and $5\times10^{-4}$. We fix it at the intermediate value $Z=10^{-4}$ so that no interpolation in metallicity is needed, and quantify the effect of this choice in Appendix~\ref{app:metallicity}. Once the two radii are determined, they set the radius ratio $r$, the scaled separation $a(t)/R_1$ entering the impact parameter in Eq.~(\ref{eq:impact_param}), and, together with the effective temperatures, the in-band flux ratio (Eq.~(\ref{eq:flux_ratio})), thereby propagating into every sampled EM observable. 

As an alternative analysis mode, we drop the mass-radius relation and treat the radii as free parameters (``free-radius'' mode). We use this mode for systems whose components are not expected to be described by the grids or when the composition of a WD is unknown. We then sample $\ln R_1$ and $r$ directly. Kepler's third law still fixes $a$ from $(m_1+m_2, P)$, and we require a detached configuration, $a > 1.2\,(R_1 + R_2)$. The radii are then constrained by the light curve itself. 

\paragraph{Out-of-eclipse modulations:}

Between eclipses the light curve is shaped by three low-order harmonic modulations following the standard decomposition of compact-binary light curves  \citep{FaiglerMazeh_2011, Shporer2017}. Each has a fixed dependence on the orbital phase $\phi(t)$ (Sec.~\ref{sec:joint}), with an amplitude set entirely by physical parameters of the binary, so no additional free parameters are introduced. In the following, we describe each modulation and the physical parameters entering its amplitude. 

\emph{Ellipsoidal variations:} Each star is tidally distorted towards its companion. As the binary components orbit, the projected area of the elongated star varies, brightening twice per orbit and producing a flux modulation $f_{\mathrm{EV}}(t) = -\alpha_{\mathrm{EV}}(t)\cos [2\phi(t)]$. Both stars are tidally distorted and contribute, so the amplitude is the flux-weighted sum 

\begin{equation}\label{eq:alpha_ev}
    \alpha_{\mathrm{EV}}(t) = \kappa_{\mathrm{EV}}\,\sin^2 \iota
    \left[\, w_1\, q\left(\frac{R_1}{a(t)}\right)^3
          + w_2\, q^{-1}\left(\frac{R_2}{a(t)}\right)^3 \right],
\end{equation}

where $q=m_2/m_1$, $w_{1,2}$ are the in-band flux fractions of the two stars, and the term $\kappa_{\mathrm{EV}} = 0.15\,(15+u)(1+g)/(3-u)$ encodes the limb darkening $u$ and gravity darkening $g$ of the distorted photospheres \citep{FaiglerMazeh_2011, Shporer2017}. The $\sin^2 \iota$ factor is the projection of the tidal elongation along the line of sight, so the modulation is largest for an edge-on orbit and vanishes for a face-on one. Only the separation $a(t)$ evolves over the observation, whereas the flux weights and $\kappa_{\mathrm{EV}}$ are constant, so the amplitude follows the orbit as $\alpha_{\mathrm{EV}} \propto a(t)^{-3}$ \citep{Shporer2017}.

\emph{Doppler beaming:} The orbital motion boosts and blueshifts the flux of the approaching star while dimming the receding one, giving a flux modulation of $f_{\mathrm{DB}}(t) = \alpha_{\mathrm{DB}}(t)\,\sin \phi(t)$. The two stars beam in opposite phase, so the net amplitude is the flux-weighted difference of their contributions \citep{Zucker_2007}, 

\begin{equation}\label{eq:alpha_DB}
    \alpha_{\mathrm{DB}}(t) = \frac{w_1\, K_1(t)\, B_1 - w_2\, K_2(t)\, B_2}{c},
\end{equation}

where the radial-velocity semi-amplitudes of the two stars are $K_1(t) = K(t)\,q/(1+q)$ and $K_2(t) = K(t)/(1+q)$, with $K(t) = 2\pi a(t) \sin \iota / P(t)$. By Kepler's third law, $K_j (t) \propto a(t)^{-1/2}$, so the beaming amplitude follows the orbit as $\alpha_{\mathrm{DB}}(t) \propto a(t)^{-1/2}$. The coefficient $B_j$ in Eq.~(\ref{eq:alpha_DB}) quantifies how strongly beaming modulates the flux of star $j$ in the observing band, capturing the shift of its blackbody spectrum under small Doppler shift of orbital motion, 

\begin{equation}\label{eq:beaming_factor}
    B_j = \frac{x_j\,e^{x_j}}{e^{x_j}-1},
\end{equation}

with $x_j = hc/(k_{\mathrm{B}} T_j \lambda_{\mathrm{obs}})$ as in
Eq.~(\ref{eq:flux_ratio}). It tends to unity in the Rayleigh-Jeans limit ($x_j \rightarrow 0$, hotter star) and to $x_j$ in the Wien limit ($x_j \rightarrow \infty$). At fixed velocity a cooler star beams more strongly per unit flux, as its steeper in-band spectrum shifts more flux across the band-pass under the same Doppler shift. 

\emph{Reflection (Irradiation):} Each star intercepts radiation from its companion and reradiates it from the hemisphere. Because both WDs are self-luminous, we treat the irradiation symmetrically as the sum of two contributions,

\begin{equation}\label{eq:refl}
    f_{\rm RF}(t) = H_2(t)\,\alpha_{21}(t)\,\frac{1-\sin\iota\cos\phi(t)}{2} + H_1(t)\,\alpha_{12}(t)\,\frac{1+\sin\iota\cos\phi(t)}{2},
\end{equation}

where $\alpha_{21}(t)$ is the excess flux from the face of the secondary heated by the primary, brightest near secondary conjunction ($\phi = \pi$), and $\alpha_{12}(t)$ the reciprocal contribution of the heated face of the primary, brightest near the primary conjunction ($\phi = 0$). The factor $\sin\iota$ is the projection of the heated hemisphere onto the line of sight. The factor $H_j(t) \in [0,1]$ is the unocculted fraction of the disk of star $j$ (computed for a uniform disk), so that the reprocessed light of a component is removed while it is eclipsed. This treats the reprocessed light as uniformly distributed over the stellar disk. It is exact outside eclipse and during a total eclipse, but approximate during partial eclipses, since the heated face is in reality brightest near the point facing the companion.

We compute each of the two amplitudes with the same energy-balance treatment of the heated face \citep{Wilson1990}, which holds at any temperature contrast. We use it in a disk-averaged form, assigning the whole heated hemisphere a single effective temperature. This temperature follows from Stefan-Boltzmann balance between the star's intrinsic flux and the flux intercepted from its companion, 

\begin{equation}\label{eq:tface}
    T_{\mathrm{face}}^4 = T_{\mathrm{ird}}^4
      + \tfrac{2}{3}\left(\frac{R_{\mathrm{irr}}}{a(t)}\right)^2 T_{\mathrm{irr}}^4,
\end{equation}

where $T_{\mathrm{irr}}$ and $R_{\mathrm{irr}}$ are temperature and the radius of the heating star, $T_{\mathrm{ird}}$ is the temperature of the heated star, and the factor $2/3$ is the average of the illumination over the visible hemisphere. The amplitude is then the in-band brightening of the heated face relative to the un-irradiated star, weighted by the star's in-band flux fraction, 

\begin{equation}\label{eq:alpha_refl}
    \alpha_{kj} = w_{k}
    \left[\frac{B_\nu(T_{\mathrm{face},k})}{B_\nu(T_{k})} - 1\right],
\end{equation}

where $B_\nu$ is the Planck function at $\lambda_{\mathrm{obs}}$, star $j$ heats star $k$, and $w_k$ is the in-band flux fraction of the heated star $k$. Applied to both directions of irradiation, this gives the two amplitudes in Eq.~(\ref{eq:refl}): the primary heating the secondary gives $\alpha_{21}$, and the secondary heating the primary gives $\alpha_{12}$. We assume no Bond albedo, i.e. all intercepted flux is reprocessed. Since $T_{\rm face}$ depends on $(R_{\rm irr}/a(t))^2$, both amplitudes follow the orbital decay as $\alpha_{kj} \propto a(t)^{-2}$ at leading order.

\paragraph{EM Likelihood:} 

The data are $N$ calibrated flux densities $y_i$ at times $t_i$ with reported uncertainties $\sigma_{{\rm phot},i}$. Their model prediction is
\begin{equation}\label{eq:em_model}
    \mu_i = F_{\nu,0}f(t_i) ,
\end{equation}

in which we define the residuals by $\rho_i = y_i - \mu_i$. The random noise of each exposure is independent from point to point and is described by Gaussian errors $\epsilon_i$ of variance $v_i = \sigma_{{\rm phot},i}^2 + \sigma_{\rm jit}^2\,\mu_i^2$, where the fractional jitter $\sigma_{\rm jit}$ absorbs unmodeled white noise. The corresponding log-likelihood is
\begin{equation}\label{eq:em_likelihood}
    \ln \mathcal{L}_{\mathrm{EM}} = -\frac{1}{2} \sum_{i=1}^{N}
    \left[ \frac{\rho_i^2}{v_i} + \ln(2\pi v_i) \right],
\end{equation}
where the normalization term is retained because $v_i$ depends on $\sigma_{\rm jit}$. In addition, errors of the photometric zero point, the extinction and the atmosphere factors $\eta_j$ affect all points identically and rescale the whole light curve without changing its shape, so they do not average down with $N$. We model them as one common scale, $y_i = s\,\mu_i + \epsilon_i$ with $s \sim \mathcal{N}(1, \sigma_s^2)$, and integrate over $s$ analytically. The result is a Gaussian likelihood with correlated residuals,
\begin{equation}\label{eq:em_likelihood_cal}
\begin{aligned}
    \ln \mathcal{L}_{\mathrm{EM}} &= -\frac{1}{2}\left[\boldsymbol{\rho}^{\rm T}\mathbf{C}^{-1}\boldsymbol{\rho} + \ln|\mathbf{C}| + N\ln 2\pi\right],\\
    \mathbf{C} &= \mathrm{diag}(v_i) + \sigma_s^2\,\boldsymbol{\mu}\boldsymbol{\mu}^{\rm T},
\end{aligned}
\end{equation}
which reduces to Eq.~(\ref{eq:em_likelihood}) for $\sigma_s = 0$. The width $\sigma_s \simeq 0.4\ln 10\,(\sigma_A^2 + \sigma_{\rm cal}^2 + \sigma_{\rm atm}^2)^{1/2}$ follows from the magnitude uncertainties of extinction, zero point and atmosphere model. 

For normalized photometry, each flux is divided by a reference level measured from the same data, so the calibration scale $s$ cancels and the distance drops out of the model. We then predict the normalized fluxes as $\mu_i = f(t_i) + c_0$, where the constant $c_0$ absorbs a small residual offset of the normalized baseline, e.g. from imperfect normalization, and is sampled only in this case. Since the normalized fluxes are close to unity, the jitter no longer needs to scale with the flux and is added as a constant, $v_i = \sigma_{{\rm phot},i}^2 + \sigma_{\rm jit}^2$. The likelihood is then Eq.~(\ref{eq:em_likelihood}) with these $\mu_i$ and $v_i$, and is independent of the distance. All analyses in this work use the calibrated likelihood of Eq.~(\ref{eq:em_likelihood_cal}).

\subsection{Joint Bayesian forward model}\label{sec:joint}

The two models introduced above describe the same physical binary and are driven by a single shared parameter vector $\boldsymbol{\theta}$. 

The EM and GW data sets originate from independent instruments with uncorrelated noise, so the joint likelihood factorizes into the product of the two, i.e. the sum of the GW and EM log-likelihoods, Eqs.~(\ref{eq:gw_like}) and~(\ref{eq:em_likelihood_cal}), 

\begin{equation}\label{eq:joint_like}
    \ln \mathcal{L}_{\mathrm{joint}}(\boldsymbol{\theta})
    = \ln \mathcal{L}_{\mathrm{GW}}(\boldsymbol{\theta})
    + \ln \mathcal{L}_{\mathrm{EM}}(\boldsymbol{\theta}).
\end{equation}

Because both terms depend on a single shared parameter vector $\boldsymbol{\theta}$, the light curve and the GW signal constrain these parameters simultaneously, tying the two messengers together into one consistent physical description. Hence, the joint likelihood is evaluated at every sample over the shared parameter vector,

\begin{equation}\label{eq:theta_joint}
    \boldsymbol{\theta} = \big\{
    \mathcal{M}_c,\, q,\, \iota,\, P,\, t_0,\, d,\,
    T_1,\, T_2,\, \psi,\, \lambda,\, \beta,\, \ln \sigma_{\mathrm{jit}},\, \Delta t_{\mathrm{R}}
    \big\},
\end{equation}

where $\mathcal{M}_c$ corresponds to the chirp mass, $q$ to the mass ratio, $\iota$ to the inclination, $P$ to the orbital period, $t_0$ to the mid-eclipse epoch time, $d$ to the distance, $T_1$ and $T_2$ to the two effective temperatures, $\psi$ to the polarization angle, $(\lambda, \beta)$ to the ecliptic sky coordinates, $\ln \sigma_{\mathrm{jit}}$ to the jitter\footnote{The jitter is added to the photometric errors to absorb any scatter not captured by the quoted errors so that the light curve does not dominate the joint posterior with spuriously small errors. It is marginalized over as a nuisance parameter.}, and $\Delta t_{\mathrm{R}}$ to a constant timing offset of the secondary eclipse, e.g.\ from the R\o{}mer delay. For free-radius simulations, the parameter vector in Eq.~(\ref{eq:theta_joint}) is extended to sample over $\ln R_1$ and the radius ratio $R_2/R_1$. Hence, a single set of physical parameters governs both the mHz GW signal and the optical light curve, and Eq.~(\ref{eq:joint_like}) combines their constraints coherently. 

For Galactic sources, we neglect cosmological distance corrections and identify the EM distance with the GW luminosity distance. Hence, the same distance parameter is sampled once through the prior and sets the EM flux scale ($\propto d^{-2}$) and the GW strain scale ($\propto d^{-1}$). The normalized EM likelihood in Eq.~(\ref{eq:em_likelihood}) is independent of the distance, whereas the calibrated EM likelihood in Eq.~(\ref{eq:em_likelihood_cal}) is not. 

The coupling between the two messengers is made explicit through a shared orbital clock, a single phase polynomial from which both models derive every time-dependent quantity. All times are measured from one barycentric time axis with both data sets measured from a common origin, which we take as the start of the GW data, $t=0$. The orbital period $P$ is defined at a fixed reference epoch $t_{\rm ref}$, which we set to $t_{\rm ref} = 0$, with GW frequency $f_{\rm ref} = 2/P$. With $x = t -t_{\rm ref}$, the accumulated number of GW cycles is 

\begin{equation}\label{eq:clock}
    Q(t) = f_{\rm ref}\, x + \frac{1}{2}\dot{f}_{\rm ref} \, x^2 + \frac{1}{6} \ddot{f}_{\rm ref}\, x^3,
\end{equation}

where $\dot{f}_{\rm ref}$ follows from Eq.~(\ref{eq:fdot}) and $\ddot f_{\rm ref} = \tfrac{11}{3}\dot f_{\rm ref}^2/f_{\rm ref}$. In this third-order Taylor expansion of the GR inspiral phase about $t_{\rm ref}$, both messengers retain the cubic term, so that the phase is truncated at the same order in the light curve and in the GW model. The sampled epoch $t_0$ is the time of a primary conjunction, which fixes the orbital phase, but not the period. It coincides with mid-eclipse for eclipsing systems, whereas for non-eclipsing systems it is fixed by the phases of the ellipsoidal and beaming modulations. The orbital phase is

\begin{equation}\label{eq:phi_orb}
    \phi(t) = \pi [ Q(t) - Q(t_0) ]
\end{equation}

so that $\phi(t_0) = 0$ and primary conjunctions occur at $\phi = 2\pi n$ for integer $n$. The orbital decay follows from the derivative of the same polynomial. The instantaneous GW frequency, period and separation are,

\begin{equation}\label{eq:a_of_t}
    { f(t) = Q'(t), \qquad P(t) = \frac{2}{f(t)}, \qquad
    \frac{a(t)}{R_1} = \frac{a_{\rm ref}}{R_1}\left[\frac{f_{\rm ref}}{f(t)}\right]^{2/3},}
\end{equation}

where $a_{\rm ref}/R_1$ is the scaled separation at $t_{\rm ref}$, from Kepler's third law at period $P$. This separation feeds the impact parameter (Eq.~(\ref{eq:impact_param})) and the out-of-eclipse modulation amplitudes (Eqs.~(\ref{eq:alpha_ev}, \ref{eq:alpha_DB}, \ref{eq:alpha_refl}), and $P(t)$ enters the radial velocity in Eq.~(\ref{eq:alpha_DB}). The GW and EM models thus share a single orbital clock. Therefore, the eclipse timing, the orbital shrinkage, the modulation amplitudes, and the GW frequency evolution all follow from the same orbital decay. The only additional timing parameter, $\Delta t_{\mathrm{R}}$, shifts the secondary eclipse by a constant offset relative to this clock, for example to account for the light-travel-time (R\o{}mer) delay. We assume the intrinsic GW phase to be twice the orbital phase, $\Phi(t) = 2\phi(t)$, with no additional free phase offset. Since $t_{\rm ref}=0$ coincides with the time origin of \textsc{GBGPU}, the clock coefficients enter the waveform directly: $f_0 = 2/P$, $\dot f$ follows from Eq.~(\ref{eq:fdot}), and $\ddot f = \tfrac{11}{3}\dot f^2/f_0$. Hence, we assume a purely GW-driven orbital decay and neglect, e.g. tidal effects or mass transfer (see Sec.~\ref{sec:discssion}). The initial phase follows from $\Phi(t_0)=0$,

\begin{equation}\label{eq:phi0}
    \Phi_0 = -2\pi\left(f_0 t_0 + \tfrac{1}{2}\dot f\, t_0^2
             + \tfrac{1}{6}\ddot f\, t_0^3\right) \pmod{2\pi},
\end{equation}

and the strain amplitude of Eq.~(\ref{eq:amp}) is evaluated at $f_0$. For any other reference epoch, the coefficients follow from an exact re-expansion of Eq.~(\ref{eq:clock}) about $t=0$. The same conversion is used to simulate and to analyze the GW data. Rather than sampling the initial phase $\Phi_0$ independently, the clock thus couples it to the EM eclipse timing. This coupling makes the joint phase information coherent across the two messengers. Since both the frequency and the initial phase are strongly correlated with the frequency drift, releasing either degrades the recovery of $\dot{f}$, and with it the chirp mass. The frequency coupling $f_0 = 2/P$ contributes most as shown in Appendix~\ref{app:phase_coupling}.

\begin{figure*}
    \centering
    \includegraphics[width=\linewidth]{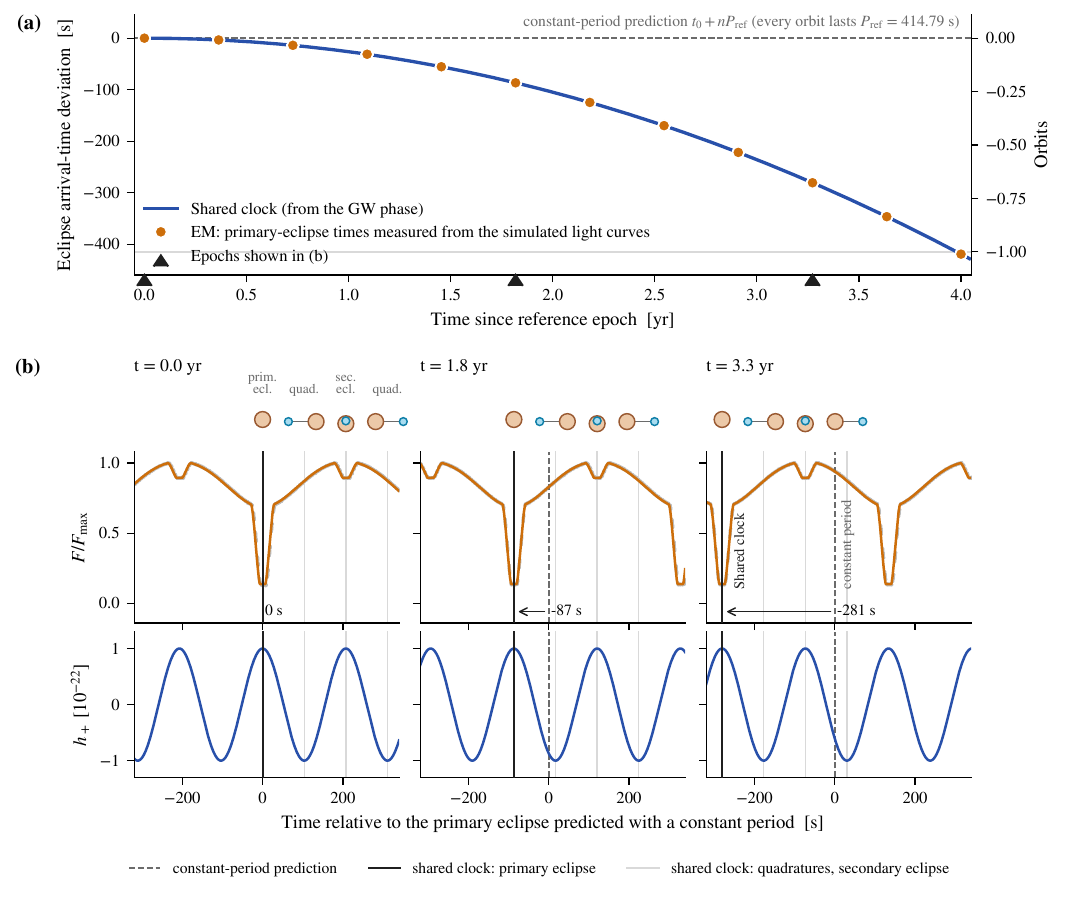}
    \caption{Shared orbital clock for ZTF~J1539+5027 over $T_{\rm obs} = 4$~yr. a) Eclipse arrival-time deviation from a constant-period prediction $t_0 + n P$ and the period measured by \cite{Burdge:2019hgl}. Markers show primary eclipse times from the light curves in the simulated EM observing windows, the line shows the same events from the GW phase passed to \textsc{GBGPU}. GR-driven decay shifts the eclipses by one full orbit ($\simeq 419$~s) for ZTF~J1539+5027 over the mission of $T_{\rm obs} = 4$~yr. Triangles mark the epochs shown in b). b) One orbit at each marked epoch, with time measured from the constant-period prediction (dashed). \textit{Top:} the binary at primary eclipse, quadrature, secondary eclipse and quadrature on the shared orbital clock. \textit{Middle:} light-curve model (solid line). \textit{Bottom:} source-frame GW polarization $h_+$. The primary eclipse and the corresponding maximum of $h_+$ stay together on the shared orbital clock while both drift away from the constant-period prediction.  
    }
    \label{fig:shared_orbital_clock_example_ZTFJ1539}
\end{figure*}

\section{Simulated data}\label{sec:simdata}

We validate the joint forward model on four simulated binaries chosen to span different EM photometric signatures. These systems serve as realistic templates rather than exact reproductions of observed binaries. We adopt their published parameters as injection values, but make simplifications where our model or the lack of available information requires them. These include treating both stars as blackbodies and adopting the same EM observing scenario and photometric band for all systems. Our results therefore characterize the performance of the inference for the binaries of these types, not new measurements of individual systems. The injected parameters are based on published EM observations and are listed in Table~\ref{tab:systems}. 

\begin{figure*}
    \centering
    \includegraphics[width=\textwidth]{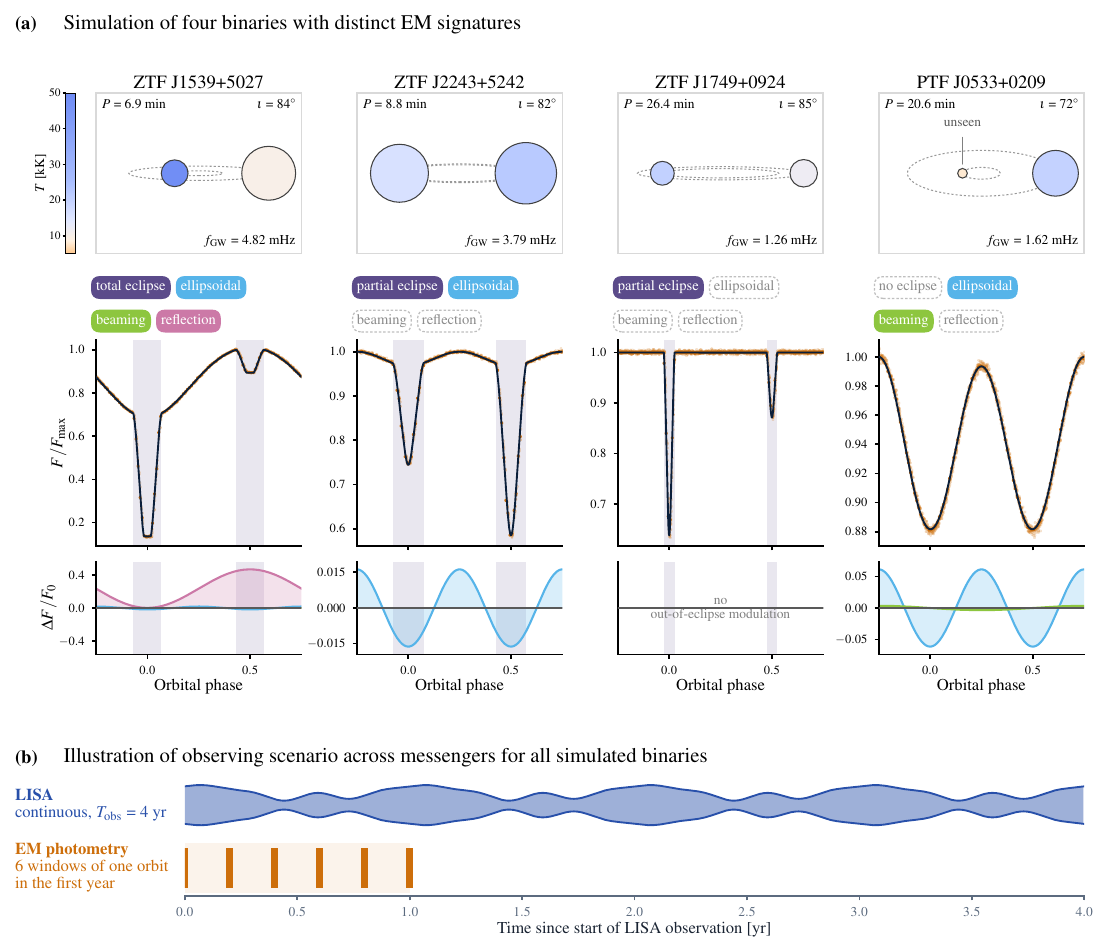}
    \caption{Simulation of four double white dwarf binaries with distinct EM signatures. (a) \textit{Top:} each binary drawn to scale with stars colored by effective temperature $T$. The orbital period $P$, the inclination $\iota$ and the GW frequency $f_0$ are also indicated. For clarity, $f_0$ is labeled $f_{\rm GW}$ in this figure, while the notation remains unchanged elsewhere. The companion of PTF~J0533+0209 is unseen and its radius and temperature are assumed. \textit{Tags:} EM signatures included in the light-curve model (filled) and not included (gray, dashed). \textit{Middle:} simulated photometry with $10$~s cadence and $1\,\%$ per point uncertainty for all six EM observing windows are shown in orange and the injected model (black). All fluxes are normalized to the maximum flux, and shaded regions mark eclipses. \textit{Bottom:} flux added ($\Delta F/F_0>0$) or removed ($\Delta F/F_0<0$) by each out-of-eclipse effect, relative to the flux $F_0$ of the two stars without modulations, in the colors of the tags. (b) Observing scenario across messengers, the same for all binaries: LISA observes continuously over $T_{\rm obs} = 4$~yr, as illustrated by the TDI A amplitude envelope of ZTF~J1539+5027, while EM photometry takes six one-orbit windows at $10$~s cadence, spread evenly over the first year of the LISA observation (bars widened for visibility).}
    \label{fig:campaign_overview}
\end{figure*}

\emph{Simulated binaries:} The systems are selected to cover a range of photometric signatures including totally, partially, and non-eclipsing configurations, with and without out-of-eclipse modulations, as well as optimal LISA SNRs from $\rho_{\rm GW} \approx 3.81$ to $\rho_{\rm GW} \approx 86.63$ at $T_{\rm obs} = 4$~yr. The lowest value lies below typical detection thresholds of $\rho_{\rm GW} \approx 7$ for Galactic binaries \citep{Blaut:2009si, Finch:2022prg}, so that such a source would not be detected by LISA alone. We include it to test whether a targeted analysis, informed by the known EM counterpart, can still extract information from a sub-threshold GW signal. We provide a detailed table of injected parameters and prior settings for each binary in Table~\ref{tab:injections_all} and note that injection and recovery always use the same forward model and the same radius treatment. Figure~\ref{fig:campaign_overview} summarizes our simulations for the four binaries. The light-curve of each binary contains only the EM signatures listed in Table~\ref{tab:systems}. 

\begin{itemize}
    \item ZTF~J1539+5027 is totally eclipsing, and its out-of-eclipse variability is dominated by reflection from the strongly irradiated companion \citep{Burdge:2019hgl}. We use this binary as our ideal reference case for which we model all four EM signatures, meaning that we add contributions from DB and EV for both stars. We assign the CO sequences of \citet{Althaus_2015} to the primary, as in \citet{Burdge:2019hgl}, and the He-core sequences of \citet{Althaus_2013} to the secondary, whose radius \citet{Burdge:2019hgl} constrained without a mass-radius relation.
    \item ZTF~J2243+5242 is a partially eclipsing, nearly equal-mass pair with EV \citep{Burdge2020_ZTFJ2243}. Since the He-core relations of \citet{Althaus_2013} underpredict its published radii, we inject the published radii and sample them freely.
    \item ZTF~J1749+0924 shows partial eclipses only and has the lowest GW frequency and GW SNR \citep{Burdge:2020end}. We assign the He-core sequences of \citet{Althaus_2013} to both components.
    \item PTF~J0533+0209 is a non-eclipsing pair whose light curve shows EV and DB. It consists of a visible He-core WD and an unseen companion, likely a CO WD \citep{Burdge:2019ron, Burdge:2020end}. We inject the companion's radius from the CO relation of \citet{Althaus_2015} with an assumed $T_1 = 8$~kK, so that it contributes $\simeq 0.6$\,\% of the flux in the $r$ band. Since the He-core grid does not cover the visible star, we sample both radii freely. 
    At the published inclination of $72.8^{+0.8}_{-1.4}{}^\circ$, the assumed companion radius would produce a shallow eclipse, which the real system does not show. We thus inject a slightly lower inclination, $\iota = 72.0^\circ$, which is still within the published uncertainty but keeps the system non-eclipsing.
\end{itemize}

\emph{GW data:} We simulate the TDI A and E channel frequency series for $T_{\rm obs} = 4$~yr at a sampling cadence of $15$~s, consisting of the signal response generated with \textsc{GBGPU} and one Gaussian noise realization drawn from the total PSD of Eq.~(\ref{eq:psd_total}), i.e., the \textsc{SciRDv1} instrumental noise together with the Galactic foreground of \citet{Robson:2018ifk}. The same PSD enters the likelihood. 

\emph{EM data:} We adopt a simplified, idealized photometric campaign in the ZTF $r$-band ($\lambda_{\rm obs} = 620$~nm) of $6$ observing windows, each covering one full orbit at a cadence of 10~s and spread evenly over the first year of the LISA observation (Fig.~\ref{fig:campaign_overview}~b). The EM data therefore constrain the orbital decay only over one year, while the GW data extend the shared orbital clock over the full $T_{\rm obs} = 4$~yr. At fixed cadence, longer-period systems receive more points per window, from $41$ (ZTF~J1539+5027) to $158$ (ZTF~J1749+0924), i.e. $246$ to $948$ points in total. This setup corresponds to dedicated high-speed photometric follow-up, as used to characterize the known ultracompact DWDs \citep[e.g.][]{Burdge:2019hgl, Burdge2020_ZTFJ2243}, rather than to survey observations. It ignores seasonal visibility, weather, and the mix of instruments and bands of a real follow-up campaign. The light curves are calibrated fluxes from the EM model at the injected parameters. We add independent Gaussian noise of $\sigma_{\rm phot} = 10^{-2}\,F_{\nu,0}$, i.e., $1$~\%, per point and multiply each data set by a single calibration factor drawn from $\mathcal{N}(1, \sigma_s)$. The scatter $\sigma_s \approx 3$--$8\,\%$ combines the absolute zero-point uncertainty ($0.015$~mag), the extinction uncertainty, and the deviation of WD atmospheres from blackbodies. 

For each system we analyze the GW data alone, the EM data alone, and both jointly. All three analyses use the same noise realizations, so the joint data set is exactly the union of the two single-messenger data sets, and differences between the posteriors reflect the information contributed by each messenger rather than noise fluctuations. We do not include spectroscopic information, such as radial velocities or spectroscopic temperatures and surface gravities, and leave this for future work. We explore the multidimensional likelihood landscape for each of the analyses with nested sampling \citep{Skilling:2006gxv}, as implemented in \textsc{dynesty} \citep{Speagle:2019ivv} using $n_{\mathrm{live}} = 2048$ live points. This value is chosen to resolve the narrow and multimodal posteriors, e.g. of $\cos\iota$ and $\psi$ for weak-signal systems. We verify that the joint inference returns statistically calibrated posteriors with a probability-probability (pp) test over $100$ injections per binary in Appendix~\ref{app:validation}.

\begin{table*}
\centering
\small
\setlength{\tabcolsep}{4.5pt}
\caption{Injected parameters and EM signatures of the four simulated systems. The EM-signature column lists the features that characterize the simulated light curve for each binary. The M--R column states whether the radii follow the CO relations by \citet{Althaus_2015} or the He relations by \citet{Althaus_2013}, identically in injection and recovery, or are sampled freely. $\rho_{\rm GW}$ is the optimal GW SNR for $T_{\rm obs} = 4$~yr. The orbit-averaged AB magnitudes of the injected systems at $620$~nm, without dust extinction, are $20.2$~mag for ZTF~J1539+5027, $19.8$~mag for ZTF~J2243+5242, $20.0$~mag for ZTF~J1749+0924 and $18.6$~mag for PTF~J0533+0209. A more detailed list of prior settings is given in Table~\ref{tab:injections_all}.} 
\label{tab:systems}
\begin{tabular}{l c c c c c c c c c c}
\toprule
System & $P$ [min] & $f_0$\,[mHz] & $m_1, m_2$ [$M_\odot$] & $\mathcal{M}_c$ [$M_\odot$] & $T_1, T_2$ [kK] & $d$ [kpc] & $\iota$ [$^\circ$] & M--R relation & EM signatures & $\rho_{\rm GW}$ \\
\midrule
ZTF~J1539+5027 & $6.91$ & $4.82$ & $0.61, 0.21$ & $0.30$ & $48.9, 10.0$ & $2.34$ & $84.15$ & CO + He & eclipses, EV, DB, RF & $86.63$ \\
ZTF~J2243+5242 & $8.80$ & $3.79$ & $0.38, 0.35$ & $0.32$ & $16.2, 22.2$ & $2.12$ & $81.88$ & free radii & eclipses, EV & $83.35$ \\
ZTF~J1749+0924 & $26.43$ & $1.26$ & $0.40, 0.28$ & $0.29$ & $20.4, 12.0$ & $1.55$ & $85.45$ & He + He & eclipses & $3.81$ \\
PTF~J0533+0209 & $20.57$ & $1.62$ & $0.65, 0.17$ & $0.28$ & $8.0^a, 20.0$ & $1.74$ & $72.00$ & free radii & EV, DB & $9.53$ \\
\bottomrule
\end{tabular}\\[2pt]
{\raggedright {$^a$Assumed temperature of the unseen companion.}\par}
\end{table*}

\section{Results}\label{sec:results}

We analyze each binary with the GW data alone, the EM data alone and both jointly and show the results in Appendix~\ref{app:priors_results}. We report the posterior medians and $90\,\%$ credible intervals for all three analyses and for each binary in Table~\ref{tab:posteriors_4yr} and also show the inferred posteriors in Figures \ref{fig:corner_ZTFJ1539}--\ref{fig:corner_PTFJ0533}.

\subsection{Breaking the chirp mass--distance and inclination--distance degeneracies}\label{sec:degeneracy}

\begin{figure*}
    \centering
    \includegraphics[width=0.95\textwidth]{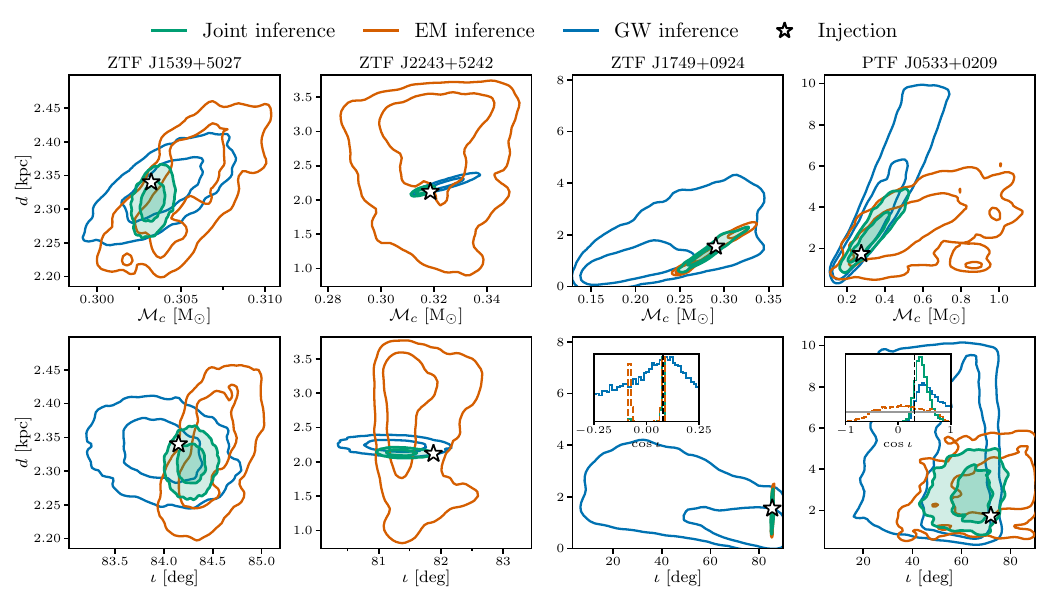}
    \caption{Chirp mass--distance (top) and inclination--distance (bottom) planes for each simulated binary and for the assumed observing campaign as illustrated in Figure~\ref{fig:campaign_overview}. The GW-only inference is shown blue, the EM-only inference is shown in orange, and the joint inference is shown in green. Contours enclose $50$\,\% and $90$\,\% of the posterior. The star marks the simulated values as injection. The inclination is folded to $[0^\circ,90^\circ]$ and the insets show $\cos\iota$ as sampled for ZTF~J1749+0924 and PTF~J0533+0209 with the injected value shown as black dashed line.}
    \label{fig:degeneracy_breaking}
\end{figure*}

Since the GW signal contains the distance only through its amplitude, $\mathcal{A}\propto\mathcal{M}_c^{5/3}f(\iota)/d$, LISA alone cannot separate a nearby, low-mass or inclined source from a distant, more massive or face-on one. Its distance precision is thus limited by its uncertainties on $\mathcal{M}_c$ and $\iota$. A light curve can remove this limitation by fixing both the chirp mass through the orbital decay and the inclination through the eclipses and modulations. 
Consequently, the light curve can unlock the GW amplitude and constrain the distance. However, how well the light curve does this depends on which EM signatures it shows. Eclipses fix the inclination and provide sharp timing marks for the orbital decay, whereas out-of-eclipse modulations alone constrain the inclination only weakly and time the orbit less precisely. Figure~\ref{fig:degeneracy_breaking} shows the $\mathcal{M}_c$--$d$ and $\iota$--$d$ planes of the four binaries.

\paragraph{Eclipsing binaries with a strong GW signal:} For ZTF~J1539+5027, LISA alone measures $d = 2.330^{+0.062}_{-0.063}$~kpc ($1.7\,\%$), limited by its $0.7\,\%$ in $\mathcal{M}_c$, with which the distance is correlated and by its $0.4\,\%$ in $\iota$. The light curve alone gives $d = 2.33 \pm 0.10$~kpc ($3.0\,\%$). In the joint analysis, the shared clock fixes $\mathcal{M}_c$ to $0.20\,\%$ and the eclipses fix $\iota = 84.28 \pm 0.21^\circ$. The joint fit then yields a distance of $d = 2.311^{+0.041}_{-0.040}$~kpc ($1.05\,\%$), a factor $1.6$ better than LISA and $2.9$
better than the light curve alone. For ZTF~J2243+5242, LISA alone constrains the distance to $d = 2.24 \pm 0.12$~kpc ($3.4\,\%$). The light curve alone leaves the distance poorly constrained, $d = 2.80^{+0.71}_{-1.55}$~kpc, since a single band flux fixes the temperatures of the two hot components only in ratio, so hotter stars further away fit equally well (cf.~Sec.~\ref{sec:Td}). In ZTF~J1539+5027, the cool, irradiated companion breaks this scaling and the light curve fixes both temperatures and thus the distance. For ZTF~J2243+5242, joint chirp mass precision of $0.65\,\%$ yields $d = 2.132 \pm 0.058$~kpc ($1.6\,\%$), a factor of $2.1$ better than LISA alone. 

\paragraph{Eclipsing binaries with a weak GW signal:} For ZTF~J1749+0924, the optimal GW SNR is only $\rho_{\rm GW} \approx 3.81$, below the typical detection thresholds, so that LISA alone would likely not identify this source in the data. As expected, the GW-only analysis leaves $\mathcal{M}_c$, $\iota$ and $d$ essentially at their priors. The EM counterpart, however, provides the shared period, phase, and inclination, so that the GW data can still contribute in the joint analysis. The light curve fixes the inclination $\iota = 85.47^{+0.52}_{-0.31}{}^\circ$, and constrains $\mathcal{M}_c$ to $10.5\,\%$ and the distance to $d = 1.41^{+0.93}_{-0.83}$~kpc. In the light curve alone, $\mathcal{M}_c$ and $d$ are degenerate. The eclipse duration fixes the radii only relative to the orbital separation, $R_{1,2}/a$, but not $a$ itself. Since the period is known, Kepler's law gives $a \propto M^{1/3}$, so that a heavier binary has a wider orbit and at fixed $R/a$, larger stars. As the flux scales as $R^2/d^2$, these larger and brighter stars reproduce the observed flux only at a larger distance, $d \propto R$. The weak GW amplitude, $\mathcal{A} \propto \mathcal{M}_c^{5/3}/d$, only gives a broad constraint but narrows the joint posterior to $\mathcal{M}_c$ at $5.7\,\%$ and
$d = 1.30^{+0.83}_{-0.50}$~kpc ($28\,\%$ instead of $46\,\%$). Whether such an EM-informed, targeted analysis can reliably detect a sub-threshold Galactic binary in the full LISA data remains to be tested in future work.

\paragraph{Non-eclipsing binary:} Without eclipses, the light curve constrains the inclination only through the amplitudes of the ellipsoidal modulation and Doppler beaming, which are degenerate with the radii and the mass ratio. For PTF~J0533+0209, LISA does not resolve $\dot f$, since the frequency drift at $1.62$~mHz is small and the Galactic foreground lowers the SNR to $\rho_{\rm GW} \approx 9.5$. Its amplitude therefore leaves $\mathcal{M}_c$ and $d$ degenerate up to the prior bound of $10$~kpc, $d = 4.6^{+4.8}_{-3.5}$~kpc. Its polarization only weakly constrains the inclination, $\iota = 55^{+17}_{-35}{}^\circ$. One year of photometry does not resolve the decay either and leaves the chirp mass ($\mathcal{M}_c = 0.57^{+0.44}_{-0.33}\,M_\odot$) and the inclination ($\iota = 71^{+17}_{-30}{}^\circ$) unconstrained. The joint analysis turns the two uninformative measurements into informative constraints. The two clocks and the inclination constraints combine into $\mathcal{M}_c = 0.34^{+0.15}_{-0.12}\,M_\odot$, $\iota = 64^{+10}_{-16}{}^\circ$ and $d = 2.8^{+1.7}_{-1.4}$~kpc, a factor of two to three tighter than either messenger alone, and all contain the injected values within their $90\,\%$ intervals. For this non-eclipsing binary, the chirp mass, the inclination and the distance are thus constrained only by the combination of both messengers. This is where the joint inference matters most. Whereas for an eclipsing binary like ZTF~J1539+5027, the light curve alone already yields percent-level masses, for a non-eclipsing binary the joint inference turns prior-dominated estimates of the chirp mass, inclination and distance into first constraints. The individual masses, however, remain unconstrained. Because these posteriors are weakly informed by the data, the joint results for this system are less robust than for eclipsing binaries and vary more with the noise realization and sampler setting. 

\subsection{Breaking the temperature-distance degeneracy}\label{sec:Td}

A calibrated light curve in a single band constrains the radii relative to the orbit (eclipse duration), the ratio of the surface brightnesses (eclipse depths) and the flux. It does not constrain the absolute temperature scale. At fixed radii, a hotter and more distant binary produces the same flux in this band as a cooler and nearer one, along $d\propto B_\nu(T)^{1/2}$. Breaking this degeneracy requires additional information. Multi-band photometry or spectroscopy can constrain temperatures, but neither is modeled here. With unknown composition, we sample the radii freely (Sec.~\ref{sec:em}). The GW amplitude, combined with $\mathcal{M}_c$ and $\iota$, determines $d$, allowing calibrated fluxes to constrain temperatures without stellar models. Their precision depends on the GW distance and flux calibration.

\begin{figure}[h!]
    \centering
    \includegraphics[width=\linewidth]{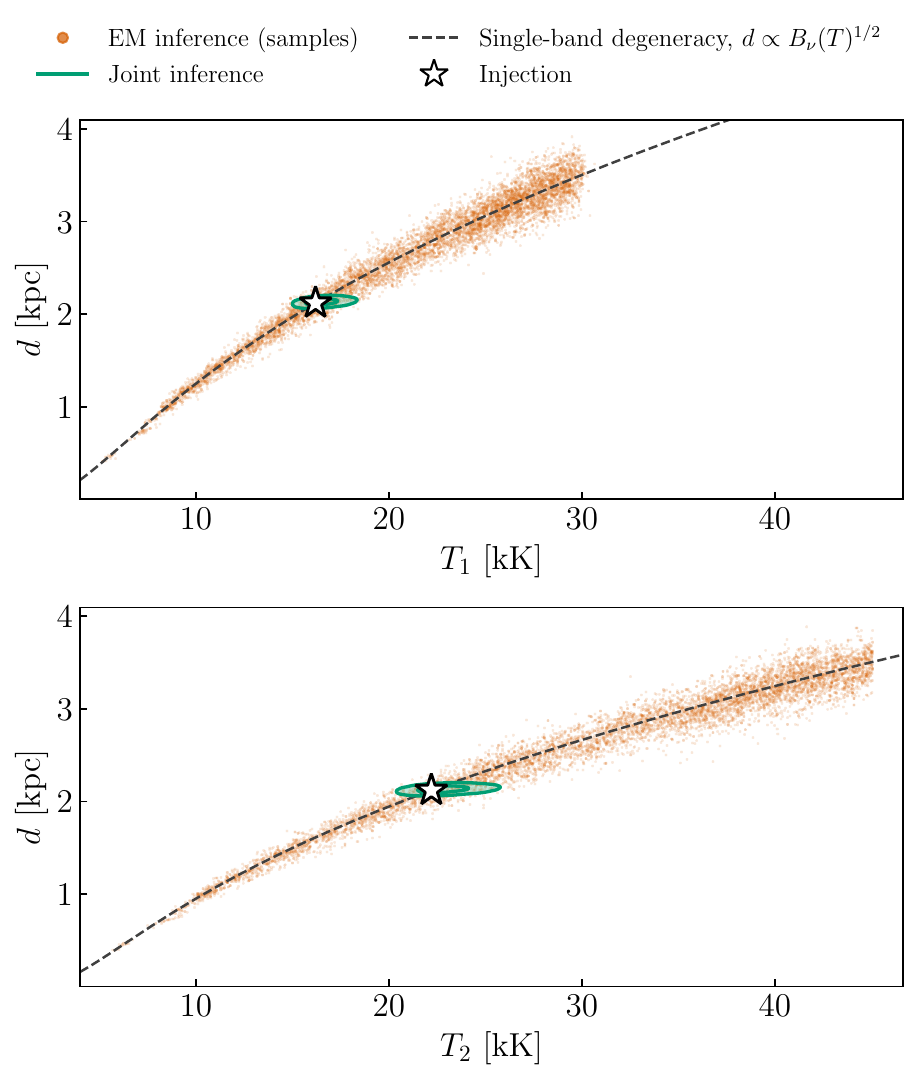}
    \caption{Temperature-distance planes for ZTF~J2243+5242 for the primary (top) and the secondary (bottom) showing the EM inference result as samples (orange) and joint inference result (green) for the observing campaign as illustrated in Figure~\ref{fig:campaign_overview}. The dashed line indicates the expected degeneracy of single-band photometry at fixed radii and surface-brightness ratio, $d \propto B_{\nu}(T)^{1/2}$ through the injection. The star indicates the simulated binary.}
    \label{fig:Td_ZTFJ2243}
\end{figure}

For ZTF~J2243+5242, the EM-only posterior extends along the degeneracy over $T_1\approx10-29$~kK, $T_2\approx13-44$~kK and $d\approx1.2$--$3.5$~kpc (reported at $90\,\%$ credible intervals in Fig.~\ref{fig:Td_ZTFJ2243} and Table~\ref{tab:posteriors_4yr}). The GW distance breaks this degeneracy so that the joint inference yields $d = 2.132 \pm 0.058$~kpc, $T_1 = 16.6^{+1.5}_{-1.2}$~kK and $T_2 = 22.9^{+2.5}_{-1.9}$~kK, i.e. $1.6\,\%$ in distance and $5$--$6\,\%$ in the temperatures, consistent with the injected values.  

For faint binaries lacking spectroscopy, multi-band photometry or known composition, joint inference with free radii can constrain both distance and temperatures. Where independent temperature constraints or reliable mass-radius relations exist, the GW distance still improves the distance and, by over-constraining the system, tests the stellar and atmosphere models and the flux calibration on which the EM-only distance relies.

\subsection{Inference of masses and radii}\label{sec:masses_radii_results}

\begin{figure}[h!]
    \centering
    \includegraphics[width=\columnwidth]{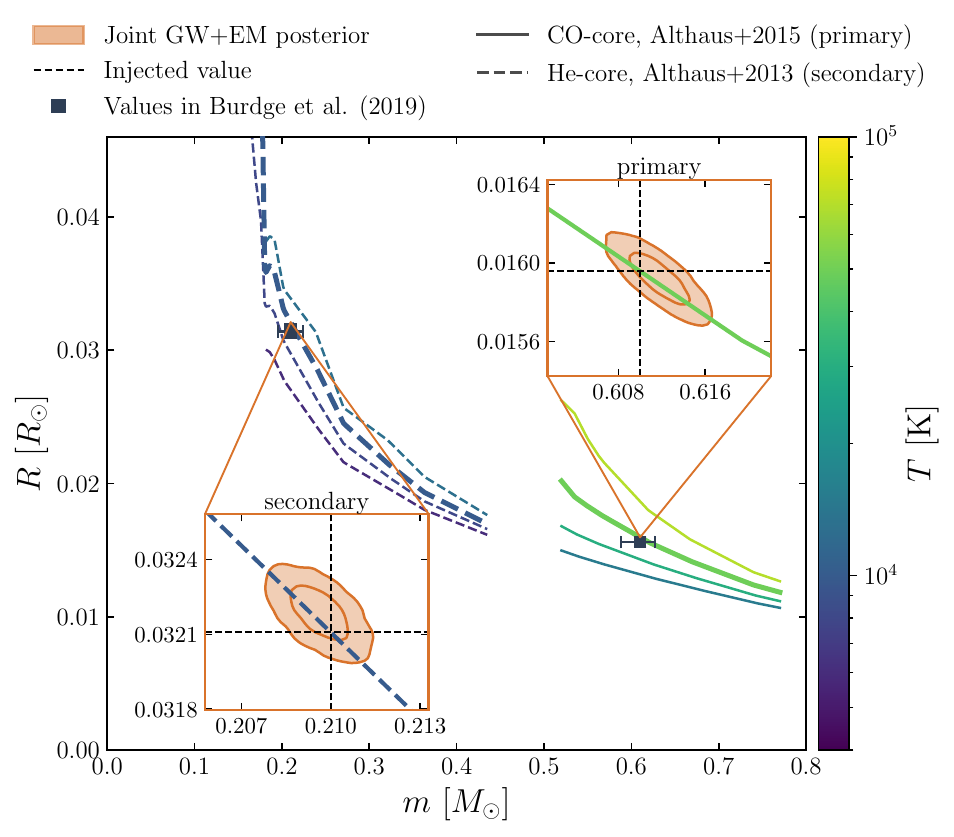}
    \caption{Component masses and radii of the simulated ZTF~J1539+5027 system inferred from the joint analysis for the observing campaign as illustrated in Figure~\ref{fig:campaign_overview}. The curves show mass-radius relations at fixed effective temperature, color-coded by $T$, whereas the solid lines correspond to CO-core sequence of \citet{Althaus_2015} used for the primary, and dashed lines to the He-core sequences of \citet{Althaus_2013} used for the secondary. The thick curves are evaluated at the injected temperatures. The insets show the joint posterior distributions in the $m$–$R$ plane for each component, with contours enclosing $50\,\%$ and $90\,\%$ of the posterior probability, together with the relation at the injected temperature. Dashed lines in the insets mark the injected values.
    }
    \label{fig:mass_radius_ZTFJ1539}
\end{figure}

For ZTF~J1539+5027 and ZTF~J1749+0924, which are analyzed with a mass-radius relation, the radii are not free parameters but their posterior samples follow from the sampled mass and temperature of each component through the WD models, identically in injection and recovery. Figure~\ref{fig:mass_radius_ZTFJ1539} illustrates this for the simulated ZTF~J1539+5027 system for the observing campaign as illustrated in Figure~\ref{fig:campaign_overview}. The joint posterior of each component lies on its respective assumed relation surface. Because the eclipses fix the radii relative to the orbit and the eclipse timing fixes $\mathcal{M}_c$, the relation turns the light curve geometry into component masses. The joint analysis for the simulated ZTF~J1539+5027 system recovers $m_1$ and $m_2$ to $0.37$--$0.38$\% and radii to $0.28-0.67$~\%, consistent with the injection. However, we note that these precisions are not the masses one could obtain from the real binary. They are statistical uncertainties under idealizations assumed in this study and that the published analysis of \citet{Burdge:2019hgl} did not make.\\
First, the mass-radius relation is treated as exact. Injection and recovery use the same sequences at a fixed metallicity and envelope hydrogen mass, whereas \citet{Burdge:2019hgl} marginalized over both for the primary. Within the metallicity range of the CO grid alone, this choice shifts $m_1$ by up to $-0.0056\,M_\odot$ ($0.9$\%) and $m_2$ by up to $+0.0014\,M_\odot$ ($0.7$\%; Table~\ref{tab:metallicity}), while differences between their evolutionary codes are not accounted for at all. Moreover, we assumed the He-core sequences from \citet{Althaus_2013} for the secondary, which was not assumed for the analysis of the real data in \citet{Burdge:2019hgl}.
Second, the orbital decay in our model is purely GR-driven, so the decay rate measured from the eclipse timing translates into $\mathcal{M}_c$ directly. \citet{Burdge:2019hgl} allowed for a tidal contribution to the decay, which weakens the constraint on the chirp mass and through it on the masses.
Third, the assumed observation campaign and simulated photometry is idealized: white Gaussian noise of $1\,\%$ per point, blackbody emission, and a light curve model identical to the one that generated the data, so that no model mismatch broadens or biases the posterior. For real data, the uncertainties of the stellar and orbital-decay models can therefore be comparable to or larger than the statistical uncertainty of relation-based masses, and need to be included in their error budget. The precisions reported here are therefore best-case values, i.e., lower limits on the uncertainties achievable for real systems.
For ZTF~J1749+0924, analyzed with the He-core relations for both components, the joint analysis recovers $m_1$ and $m_2$ to $7.8$ and $11\,\%$ and the radii to $8$--$9\,\%$, consistent with the injection. With its weak GW signal, LISA improves the chirp mass by a factor of $1.8$ over the light curve alone, but the masses and radii only marginally.

For the two systems analyzed in the ``free-radius'' mode, ZTF~J2243+5242 and PTF~J0533+0209, the component masses follow only from $\mathcal{M}_c$ and $q$. The light curve constrains $q$ only through the amplitude of the ellipsoidal modulation, which scales as $q\,(R_1/a)^3$. This means a larger mass ratio with a smaller radius produces the same amplitude as a smaller mass ratio with a larger radius, so that $q$ and $R_1$ are degenerate. For ZTF~J2243+5242, the joint analysis measures the chirp mass with a precision of $0.65\,\%$, a factor of $7.4$ better than the light curve alone and $2.8$ better than LISA alone. However, $q$ remains prior-dominated in both the EM-only and the joint analysis so that the component masses are constrained only to $24\,\%$ ($m_1$) and $15\,\%$ ($m_2$), with no gain from the GW data. The radii are measured to $7.6\,\%$ ($R_1$) and $5.5\,\%$ ($R_2$), a factor $1.4$--$1.5$ better than from the light curve alone. This gain is indirect. The shape of a partial eclipse depends on both the inclination and the relative sizes of the stars, so that a slightly different inclination combined with a different radius ratio produces almost the same eclipse. Since LISA measures the inclination independently, from the ratio of the two GW polarizations, the joint posterior determines it more precisely and removes this degeneracy. In our simulated noise realization, $\iota$ comes out $\sim2\sigma$ below the injected value. Since the GW-only and EM-only posteriors are both shifted slightly low by their noise, the narrower joint posterior inherits this offset. This is a statistical fluctuation rather than a bias, consistent with the calibrated posteriors in Appendix~\ref{app:validation}. Because the radii are tied to the inclination through the eclipse shape, their joint posteriors shift with it and lie just outside the $90\,\%$ credible intervals of the injection. 

For the non-eclipsing binary PTF~J0533+0209, the EM-only posteriors for $\mathcal{M}_c$, $q$, and the masses are prior dominated. The joint analysis weakly constrains $\mathcal{M}_c$ and $m_2$ to 31\% and 61\%, respectively, and measures the visible star's radius to $20$~\%, a factor of $2.1$ more precisely than the light curve alone. The unseen companion's radius and temperature remain unconstrained. Without a mass-radius relation, the joint analysis improves constraints on chirp mass, inclination, distance, temperatures, and moderately, radii, but not individual masses because $q$ remains unconstrained. By contrast, the mass-radius relation for ZTF~J1539+5027 turns the eclipse radii into masses to better than $0.4$~\%. 

\subsection{Gains from the shared orbital clock}\label{sec:orbital_clock_gains}

The joint analysis measures the chirp mass better than either messenger alone, e.g., to $0.20\,\%$ for ZTF~J1539+5027. Combining the GW-only and EM-only results  ($0.67\,\%$ and $0.70\,\%$) as independent measurements, $\sigma^{-2} = \sigma_{\rm GW}^{-2} + \sigma_{\rm EM}^{-2}$, would give only $0.48\,\%$, a factor $2.4$ less precise. The additional gain comes from the shared orbital clock. LISA measures $\mathcal{M}_c$ through $\dot{f}$, which over a finite observation is strongly correlated with GW frequency and phase. In the joint model both follow from the light curve, mainly through the shared period $f_0 = 2/P$, so that LISA's measurement of $\dot{f}$ is no longer diluted by their uncertainty. Without the shared orbital clock, the joint chirp mass degrades to $\approx 0.43\,\%$, close to the $\approx 0.48\,\%$ of the independent combination. For ZTF~J1539+5027, where both messengers already measure $\mathcal{M}_c$ to sub-percent precision, this gain is mainly methodological and is unlikely to change the astrophysical interpretation. Its practical value lies in the observing time. With the shared clock, LISA reaches a given chirp-mass precision in about half the time (Appendix~\ref{app:phase_coupling}), which matters most for weaker or lower-frequency systems such as ZTF~J1749+0924 and PTF~J0533+0209.

The shared orbital clock can also constrain the GW polarization angle $\psi$, a parameter which describes the orientation of the projected orbit on the sky. The light curve does not constrain $\psi$ itself, but fixes the GW initial phase $\Phi_0$ through the eclipse epoch $t_0$ (Eq.~\ref{eq:phi0}). This helps only if $\psi$ and $\Phi_0$ are degenerate in the GW signal, which is the case when the polarization is elliptical. The eclipsing binaries with high GW SNR, ZTF~J1539+5027 and ZTF~J2243+5242, are seen nearly edge-on, so that their WDs move back and forth along a line on the sky. Their GW signals stretch space along a fixed direction (linear polarization), and $\psi$ is the orientation of this direction. LISA measures it directly from the signal to $\simeq0.01$~rad, with no gain from the light curve, since for linear polarization $\psi$ is not degenerate with $\Phi_0$. Seen at a lower inclination, the orbit of the non-eclipsing binary PTF~J0533+0209 ($\iota = 72^\circ$) projects onto an ellipse, and the direction of the stretching rotates during each orbit (elliptical polarization). LISA alone then cannot tell whether the orbit is slightly rotated on the sky or the WDs are slightly ahead or behind in their orbit, since both produce almost the same GW signal. The light curve fixes the initial phase $\Phi_0$ through $t_0$, which improves $\psi$ by a factor of three, to $1.048^{+0.114}_{-0.089}$~rad (cf.~Figure~\ref{fig:corner_PTFJ0533}). For ZTF~J1749+0924, the GW signal alone is too weak to constrain $\psi$. With $\iota$ and $t_0$ fixed by the eclipses, the joint analysis constrains the GW polarization to $\psi \approx 2.9$~rad of width $\sim 0.2$~rad. Its posterior lies at the edge of the range of $\psi$ and continues at the opposite edge (since rotating the orbit by $180^\circ$ gives the same orientation), so it looks bimodal in Figure~\ref{fig:corner_ZTFJ1749}.

\section{Discussion}\label{sec:discssion}

The results of our analysis rest on several assumptions which include idealized single-band photometry, blackbody emission, an exact mass-radius relation where one is used, an orbital decay driven by GW emission alone, and an idealized GW data analysis. Injection and recovery share this model, so the uncertainties in Sec.~\ref{sec:results} are statistical precisions under these assumptions. The assumptions set the absolute precisions, but not which parameters each messenger measures. 
In particular, we analyzed each source in isolation, whereas real LISA data contain the superposed signals of all sources, so that a global fit of the full data set is needed to first extract the individual Galactic binaries before they can be matched to their EM counterparts and analyzed jointly.

Another natural question is how our results depend on the simulated EM observing strategy. To quantify this dependence, we repeat our analyses for a much more optimistic EM observing scenario in which we distribute 12 EM observing windows evenly over the four years of LISA observation (Table~\ref{tab:em_campaign}). Shortening the EM campaign from twelve EM windows over four years to our base case of six EM windows over one year degrades the EM-only chirp mass by a factor of $18$. The joint chirp mass degrades only by a factor of $2.7$--$3.8$, since LISA measures the orbital decay over its full four years, while the light curve, even from a short EM campaign, fixes the GW frequency and initial phase through $P$ and $t_0$. The joint distance changes by only a factor of $1.1$--$1.2$, since it rests on the GW amplitude, whereas the component masses and radii follow the light curve and improve by factors of up to two with the long campaign. A long baseline, high-speed photometric follow-up thus makes the light curve the main source of the chirp mass measurement, whereas a short-baseline campaign makes LISA's contribution essential. Moreover, we note that many LISA binaries found in surveys such as LSST \citep{LSSTScience:2009jmu} or with epoch photometry from Gaia DR4 \citep{Gaia:2016zol} will lack such follow-up and instead have sparse photometry spread over many orbits. Our framework applies to such data as well, since the shared orbital clock does not require continuous coverage. However, quantifying the joint gain for survey cadences is left for future work.

\begin{table}
\caption{Relative $1\sigma$ uncertainties (in \%) of the EM-only and joint analyses at
$T_{\rm obs}=4$\,yr for two EM campaigns: twelve one-orbit windows spread over the four years of the LISA observation, and our base case of six windows over the first year. Italic numbers mark prior-dominated values.}
\label{tab:em_campaign}
\centering
\small
\setlength{\tabcolsep}{4pt}
\begin{tabular}{llcccc}
\hline\hline
 & & \multicolumn{2}{c}{12 windows / 4 yr} & \multicolumn{2}{c}{6 windows / 1 yr} \\
\cline{3-4}\cline{5-6}
System & & EM & Joint & EM & Joint \\ \hline
ZTF~J1539+5027 & $\mathcal{M}_c$ & 0.039 & 0.053 & 0.70 & 0.20 \\
 & $m_1$ & 0.26 & 0.25 & 0.51 & 0.37 \\
 & $m_2$ & 0.21 & 0.21 & 1.1 & 0.38 \\
 & $R_1$ & 0.50 & 0.51 & 0.86 & 0.66 \\
 & $R_2$ & 0.17 & 0.18 & 0.37 & 0.27 \\
 & $\iota$ & 0.10 & 0.099 & 0.29 & 0.15 \\
 & $d$ & 1.5 & 0.94 & 3.0 & 1.0 \\
\hline
ZTF~J2243+5242 & $\mathcal{M}_c$ & 0.26 & 0.24 & 4.8 & 0.65 \\
 & $m_1$ & 17 & 16 & 26 & 24 \\
 & $m_2$ & 12 & 12 & 15 & 15 \\
 & $R_1$ & 6.9 & 5.9 & 11 & 7.6 \\
 & $R_2$ & 5.2 & 4.7 & 7.6 & 5.5 \\
 & $\iota$ & 0.28 & 0.19 & 0.49 & 0.26 \\
 & $d$ & 42 & 1.3 & 35 & 1.6 \\
\hline
ZTF~J1749+0924 & $\mathcal{M}_c$ & 4.8 & 2.9 & 10.5 & 5.7 \\
 & $m_1$ & 6.8 & 6.2 & 8.4 & 7.9 \\
 & $m_2$ & 10 & 6.8 & \textit{16} & \textit{11} \\
 & $R_1$ & 7.9 & 4.6 & 11 & 9.0 \\
 & $R_2$ & 6.9 & 5.0 & 7.1 & 7.6 \\
 & $\iota$ & 0.26 & 0.21 & 0.30 & 0.29 \\
 & $d$ & 23 & 12 & 46 & 28 \\
\hline
PTF~J0533+0209 & $\mathcal{M}_c$ & 15 & 13 & \textit{92} & 31 \\
 & $m_1$ & \textit{30} & \textit{35} & \textit{49} & \textit{28} \\
 & $m_2$ & 26 & 18 & \textit{184} & 61 \\
 & $R_1$ & 32 & 22 & 40 & 49 \\
 & $R_2$ & 19 & 8.8 & 43 & 20 \\
 & $\iota$ & \textit{19} & 8.1 & \textit{22} & 11 \\
 & $d$ & 27 & 25 & \textit{79} & 60 \\
\hline
\end{tabular}
\end{table}

Our model further attributes the orbital decay to GW emission alone. Tidal interaction between the two WDs can remove additional orbital angular momentum and thus speed up the decay, $\dot P=\dot P_{\rm GW}+\dot P_{\rm tide}$. This is also an inconsistency within our model since the ellipsoidal variations assume tidally distorted stars, whereas the orbital clock neglects the tidal contribution to the decay. Our model would then attribute the entire decay to GW emission and overestimate the chirp mass. LISA, which traces $\dot{f}$, would yield the same biased value. Masses inferred with a mass-radius relation are therefore affected twice, by the assumed relation itself (Appendix~\ref{app:metallicity}) and through the chirp mass. Since the GW amplitude does not depend on the decay, a chirp mass derived from it, using the inclination and distance from the light curve, would test for such a tidal contribution. Quantifying this requires simulations that include tides, which we leave for future work. Finally, we assume the EM counterpart is identified, which is guaranteed for known verification binaries, but for new LISA detections requires matching the GW frequency and sky localization to a periodic optical variable \citep{Korol2017}.

\section{Conclusion}\label{sec:conclusion}

We have presented a joint Bayesian framework for the simultaneous inference of GW and EM observations of detached double white dwarfs. Both messengers share a single orbital clock and we assume the orbital decay to be driven by GW emission alone. A single parameter vector thus describes both data sets, so that all shared quantities are constrained consistently by the two messengers. We applied this framework to simulated known binaries with different photometric signatures and GW signal-to-noise ratios. Our main findings are:

   \begin{enumerate}
      \item \textit{The messengers are complementary:} The light curve provides the binary geometry and the orbital timing, while LISA measures the distance, the orbital decay and an independent inclination. Combined they break the $\mathcal{M}_c$--$d$ and $\iota$--$d$ degeneracies for all four binaries (Fig.~\ref{fig:degeneracy_breaking}).
      \item \textit{The shared orbital clock couples the two messengers}: The light curve fixes the GW frequency and phase, reducing uncertainty from LISA's orbital-decay measurement. For ZTF~J1539+5027, the joint chirp mass precision reaches $0.20\,\%$, a factor of $2.4$ better than an independent combination (Sec.~\ref{sec:orbital_clock_gains}), so that LISA reaches a given $\mathcal{M}_c$ precision in about half the observing time (Appendix~\ref{app:phase_coupling}).
      \item \textit{Without knowledge of stellar composition, multi-band data or spectroscopy, the GW distance can constrain the temperatures:} A single-band light curve leaves the temperatures and the distance degenerate. For ZTF~J2243+5242, the joint analysis measures the distance to $1.6\,\%$ and both temperatures to $5$--$6\,\%$, from the GW amplitude and the EM flux (Sec.~\ref{sec:Td}).
      \item \textit{The joint gain persists even at low GW SNR:} For ZTF~J1749+0924, LISA alone constrains almost nothing, but together with the eclipses it narrows the $\mathcal{M}_c$--$d$ degeneracy of the light curve, from $10.5$ to $5.7\,\%$ in $\mathcal{M}_c$ and from $46$ to $28\,\%$ in the distance.
      \item \textit{For non-eclipsing binaries, only the joint analysis constrains the binary:} For PTF~J0533+0209, neither LISA nor the light curve constrains the chirp mass, inclination, or distance beyond the prior. Jointly, they constrain all three two to three times better than either messenger alone (Fig.~\ref{fig:degeneracy_breaking}).
      \item \textit{The joint gain depends on the photometric campaign:} EM observations over a long baseline make the light curve the main source of chirp-mass information, while short campaigns make LISA more essential (Sec.~\ref{sec:discssion}).
   \end{enumerate}

Our conclusions rest on the assumptions made in this study. To apply the framework to real binaries, these idealizations have to be replaced by more realistic models and data. Hence, extending the framework to multi-band and spectroscopic data, and tidal orbital decay are natural next steps. The ongoing LSST of the Vera C. Rubin Observatory and the recently released Gaia DR4 provide such data for many LISA binaries. Combined with the LISA data, these observations will allow joint analyses of many DWDs in both light and GWs. The framework presented in this study is a step towards such a multi-messenger study of the Galactic DWD population.

\begin{acknowledgements}
      N. K. and A. L. acknowledge support by the ANR GalaxyFIT project, grant ANR-24-CE31-5542 of the French Agence Nationale de la Recherche. A.W. C. acknowledges support from NASA LPS-80NSSC26K0342. A.P. acknowledges financial support from the CNRS through the MITI interdisciplinary programs through its exploratory research program. N.K., A. L. and A. P. further acknowledge support by the French Agence Nationale de la Recherche. The authors thank the CNES for support for this research. Computations have been done on the 'Mesocentre SIGAMM' machine, hosted by Observatoire de la Cote d'Azur. This work benefitted from support from “Observatoire de la Côte d’Azur”, through the “Axe Ondes Gravitationnelles et multimessager”.
\end{acknowledgements}

\appendix

\onecolumn
\section{Simulation settings and results}\label{app:priors_results}

\begin{figure}
    \centering
    \includegraphics[width=\textwidth]{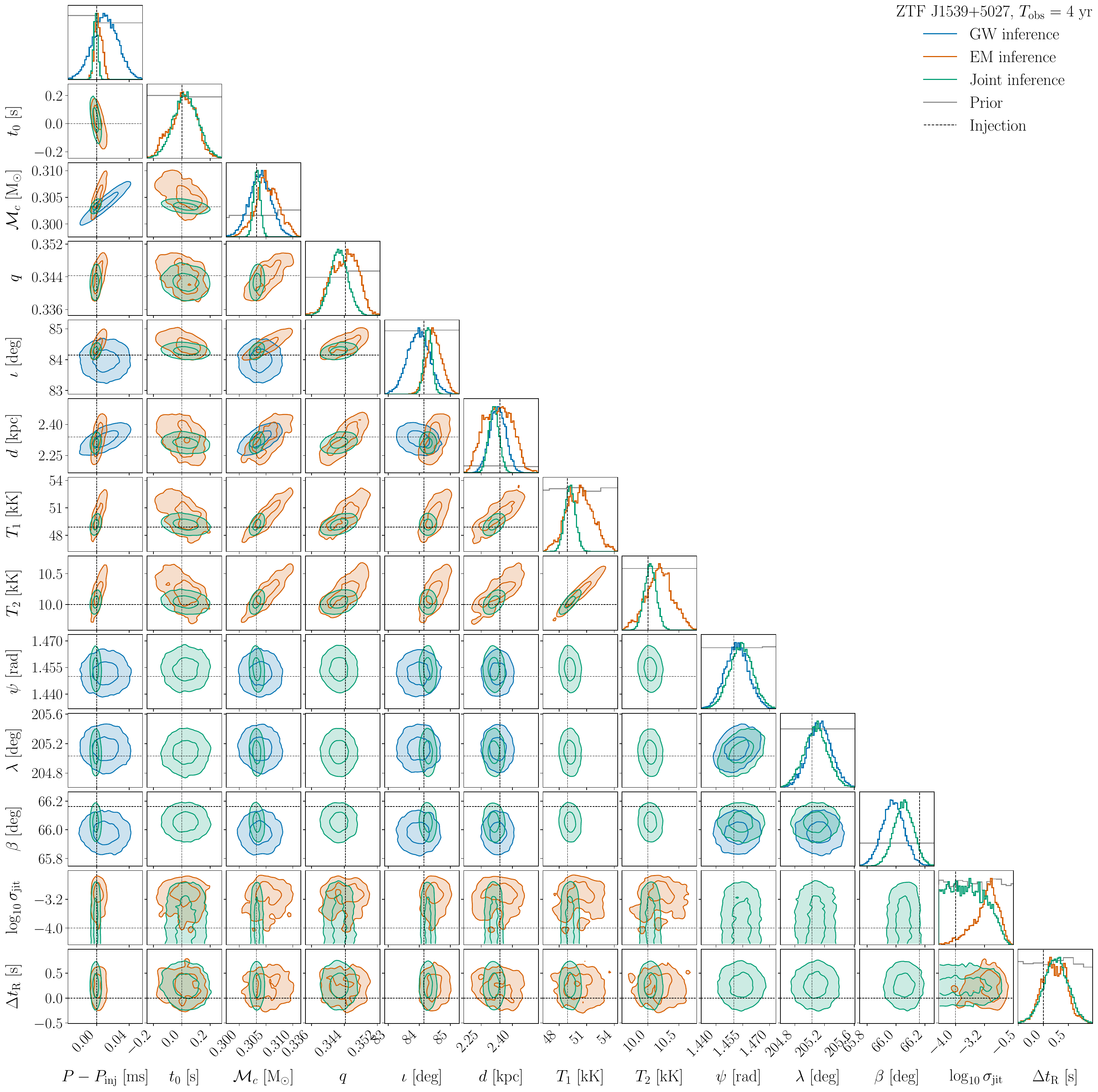}
    \caption{Posterior distributions for the binary ZTFJ1539+5027 at $T_{\rm obs} = 4$~yr, simulated with EM signatures including total eclipses, ellipsoidal variations, Doppler beaming, irradiation and with the assumed observing scenario as shown in Fig.~\ref{fig:campaign_overview} (b). Shown are the results from all analyses including the GW-only (blue), EM-only (orange), and joint GW+EM (green) parameter estimation simulations using the same noise realizations. The gray line represent the effective prior of the joint analysis and the black dashed lines mark the injected values. An analysis is shown only for the parameters its model contains. 
    }
    \label{fig:corner_ZTFJ1539}
\end{figure}

\begin{figure}
    \centering
    \includegraphics[width=\textwidth]{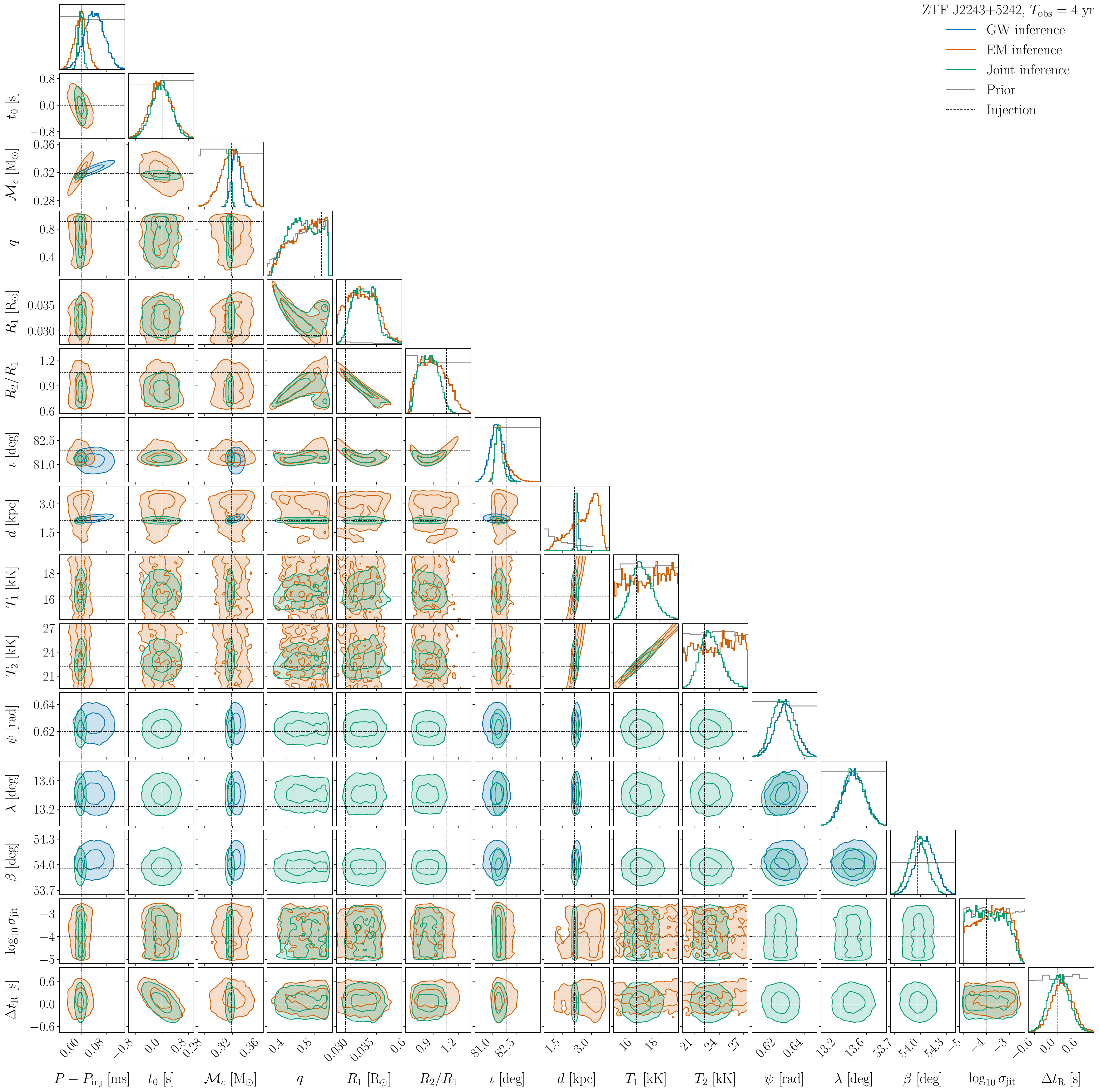}
    \caption{Posterior distributions for the binary ZTFJ2243+5242 at $T_{\rm obs} = 4$~yr, simulated with EM signatures including partial eclipses, ellipsoidal variations and with the assumed observing scenario as shown in Fig.~\ref{fig:campaign_overview} (b). Shown are the results from all analyses including the GW-only (blue), EM-only (orange), and joint GW+EM (green) parameter estimation simulations using the same noise realizations. The gray line represent the effective prior of the joint analysis and the black dashed lines mark the injected values. An analysis is shown only for the parameters its model contains. 
    }
    \label{fig:corner_ZTFJ2243}
\end{figure}

\begin{figure}
    \centering
    \includegraphics[width=\textwidth]{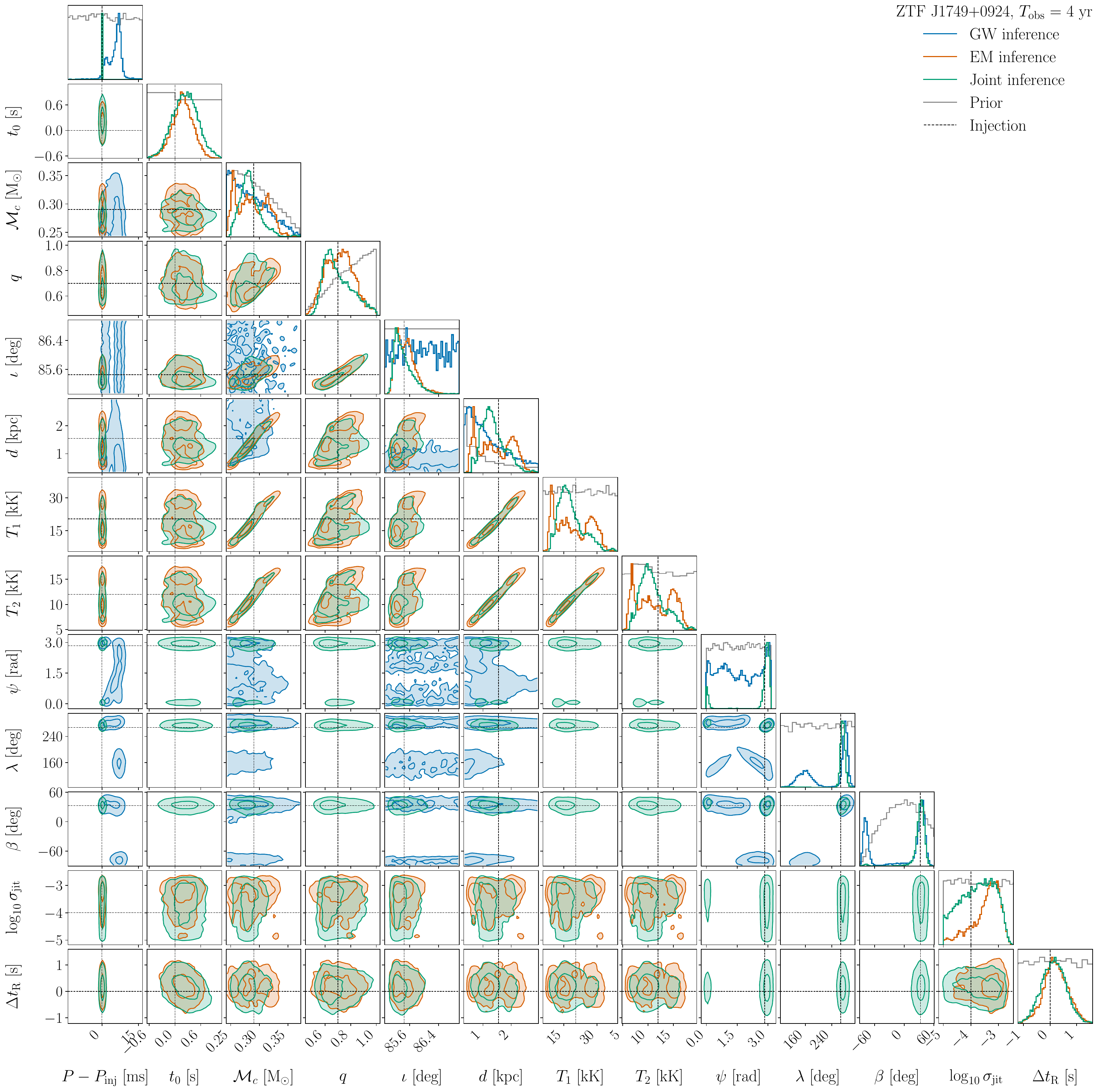}
    \caption{Posterior distributions for the binary ZTFJ1749+0924 at $T_{\rm obs} = 4$~yr, simulated with EM signatures including partial eclipses and with the assumed observing scenario as shown in Fig.~\ref{fig:campaign_overview} (b). Shown are the results from all analyses including the GW-only (blue), EM-only (orange), and joint GW+EM (green) parameter estimation simulations using the same noise realizations. The gray line represent the effective prior of the joint analysis and the black dashed lines mark the injected values. An analysis is shown only for the parameters its model contains. 
    }
    \label{fig:corner_ZTFJ1749}
\end{figure}

\begin{figure}
    \centering
    \includegraphics[width=\textwidth]{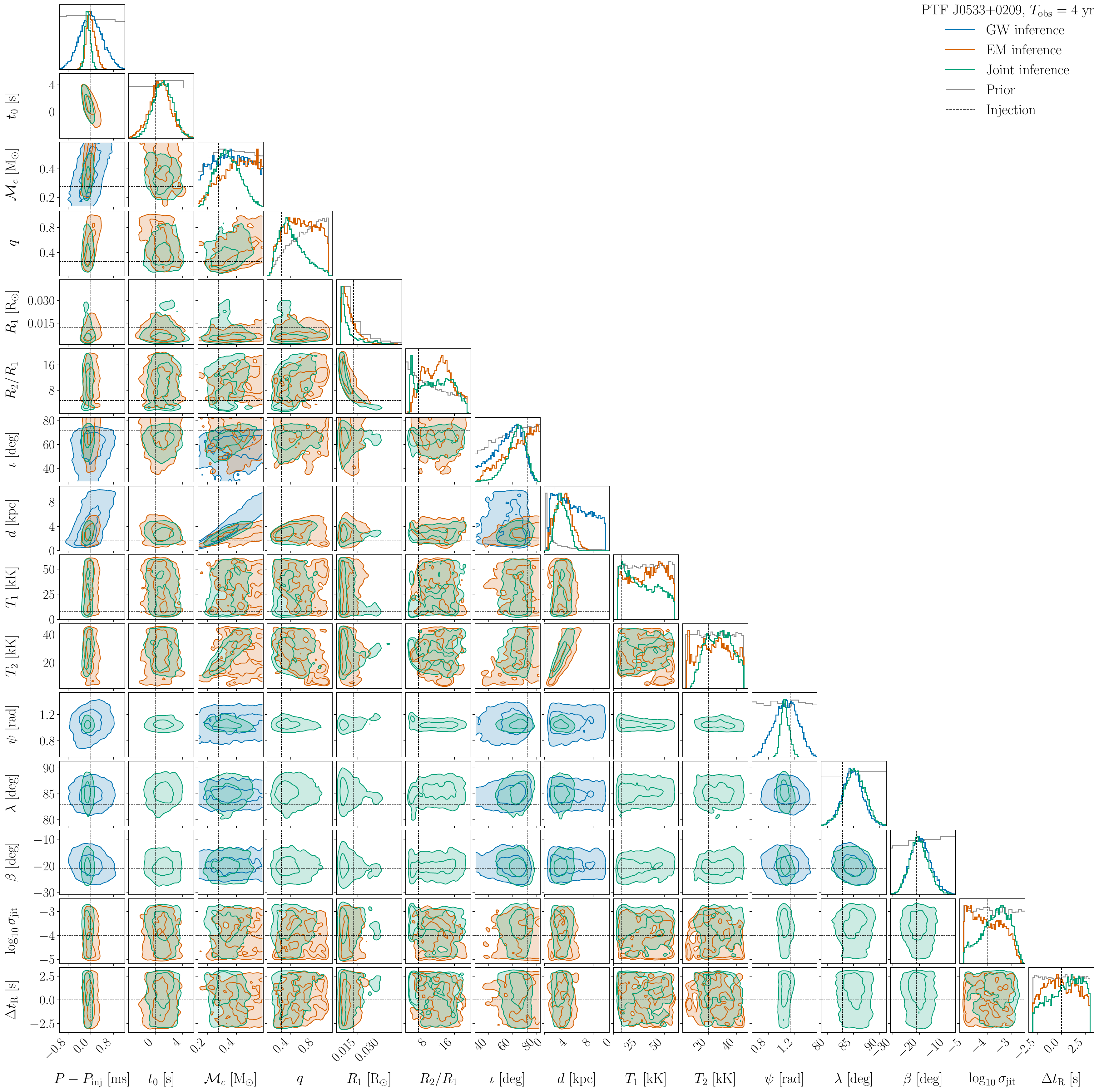}
    \caption{Posterior distributions for PTFJ0533+0209 at $T_{\rm obs} = 4$~yr, simulated with EM signatures including ellipsoidal variations and Doppler beaming and with the assumed observing scenario as shown in Fig.~\ref{fig:campaign_overview} (b). Shown are the results from all analyses including the GW-only (blue), EM-only (orange), and joint GW+EM (green) parameter estimation simulations using the same noise realizations. The gray line represent the effective prior of the joint analysis and the black dashed lines mark the injected values. An analysis is shown only for the parameters its model contains. 
    }
    \label{fig:corner_PTFJ0533}
\end{figure}

In Table~\ref{tab:injections_all}, we provide a more detailed overview of the injected parameter values, prior settings, and literature references for the four simulated binaries in our studies. Our inferred results for each binary and each inference are presented in Figures \ref{fig:corner_ZTFJ1539} to \ref{fig:corner_PTFJ0533}.

\providecommand{\msun}{M_{\odot}}
\providecommand{\rsun}{R_{\odot}}
\providecommand{\U}{\mathcal{U}}
\providecommand{\Mc}{\mathcal{M}_{\mathrm{c}}}

\begingroup
\footnotesize
\setlength{\tabcolsep}{4pt}\renewcommand{\arraystretch}{0.93}
\setlength{\LTcapwidth}{\textwidth}
\begin{longtable}{@{}>{\raggedright\arraybackslash}p{0.19\textwidth}>{\raggedright\arraybackslash}p{0.225\textwidth}>{\raggedright\arraybackslash}p{0.24\textwidth}>{\raggedright\arraybackslash}p{0.29\textwidth}@{}}
\caption{Injected parameter values, prior settings, and literature references for the four simulated binaries. Component masses $(m_1,m_2)$ are not sampled directly but derived from $(\Mc,q)$ and sampled points are additionally required to fall within the listed mass ranges. We label the more massive component as star~1 and literature component labels are given where they differ.}
\label{tab:injections_all}\\
\toprule
Parameter & Injected value & Prior setting & Reference \\
\midrule
\endfirsthead
\multicolumn{4}{@{}l}{\tablename~\thetable{} -- continued}\\
\toprule
Parameter & Injected value & Prior setting & Reference \\
\midrule
\endhead
\midrule
\multicolumn{4}{r@{}}{\textit{continued on next page}}\\
\endfoot
\bottomrule
\endlastfoot
%
\multicolumn{4}{@{}l}{\textbf{ZTF\,J1539+5027} \quad total eclipses $+$ ellipsoidal variation $+$ Doppler beaming $+$ reflection}\\[1pt]
Primary mass $m_1$            & $0.610\,\msun$ & derived; $[0.506, 0.826]\,\msun$ & \citet{Burdge:2019hgl} \\
Secondary mass $m_2$          & $0.210\,\msun$ & derived; $[0.155, 0.435]\,\msun$ & \citet{Burdge:2019hgl} \\
Chirp mass $\Mc$              & $0.303226\,\msun$ & $\U(0.13, 1.25)\,\msun$ & derived from injected $m_1, m_2$ \\
Mass ratio $q$                & $0.344262$ & $\U(0, 1)$ & derived from injected $m_1, m_2$ \\
Orbital period $P$            & $414.7915404$\,s & $\U(P_0\pm4.99\times10^{-8}\,\mathrm{d})$ & \citet{Burdge:2019hgl} \\
Inclination $\iota$           & $84.15^\circ$ ($\cos\iota=0.101924$) & $\cos\iota\sim\U(-1,1)$ & \citet{Burdge:2019hgl} \\
Distance $d$                  & $2.34$\,kpc & $\log\U(0.1, 10.0)$\,kpc & \citet{Burdge:2019hgl} \\
Eff.\ temperature $T_1$       & $48\,900$\,K & $\U(4\,000, 60\,000)$\,K & \citet{Burdge:2019hgl} \\
Eff.\ temperature $T_2$       & $10\,000$\,K (upper limit) & $\U(4\,000, 45\,000)$\,K & \citet{Burdge:2019hgl} \\
Polarization $\psi$           & $1.45$\,rad & $\U(0, \pi)$ & random-draw from prior \\
Ecliptic longitude $\lambda$  & $205.0315^\circ$ & $\U(0, 360)^\circ$ & \citet{gaia_dr3} \\
Ecliptic latitude $\beta$     & $66.1616^\circ$ & $\arcsin\U(-1, 1)$ & \citet{gaia_dr3} \\
\midrule
\multicolumn{4}{@{}l}{\textbf{ZTF\,J2243+5242} \quad partial eclipses $+$ ellipsoidal variation}\\[1pt]
Primary mass $m_1$            & $0.384\,\msun$ & derived; $[0.15, 1.40]\,\msun$ & \citet{Burdge2020_ZTFJ2243} ($M_B$) \\
Secondary mass $m_2$          & $0.349\,\msun$ & derived; $[0.10, 1.40]\,\msun$ & \citet{Burdge2020_ZTFJ2243} ($M_A$) \\
Chirp mass $\Mc$              & $0.318620\,\msun$ & $\U(0.13, 1.25)\,\msun$ & derived from injected $m_1, m_2$ \\
Mass ratio $q$                & $0.908854$ & $\U(0, 1)$ & derived from injected $m_1, m_2$ \\
Radius $R_1$                  & $0.0291\,\rsun$ & $\log\U(0.004, 0.2)\,\rsun$ & \citet{Burdge2020_ZTFJ2243} ($R_B$) \\
Radius ratio $R_2/R_1$        & $1.0584$ ($R_2=0.0308\,\rsun$) & $\U(0.05, 20)$ & \citet{Burdge2020_ZTFJ2243} ($R_A/R_B$) \\
Orbital period $P$            & $527.934814$\,s & $\U(P_0\pm6.35\times10^{-8}\,\mathrm{d})$ & \citet{Burdge2020_ZTFJ2243} \\
Inclination $\iota$           & $81.88^\circ$ ($\cos\iota=0.141247$) & $\cos\iota\sim\U(-1,1)$ & \citet{Burdge2020_ZTFJ2243} \\
Distance $d$                  & $2.12$\,kpc & $\log\U(0.1, 10.0)$\,kpc & \citet{Burdge2020_ZTFJ2243} \\
Eff.\ temperature $T_1$       & $16\,200$\,K & $\U(4\,000, 45\,000)$\,K & \citet{Burdge2020_ZTFJ2243} ($T_B$) \\
Eff.\ temperature $T_2$       & $22\,200$\,K  & $\U(4\,000, 45\,000)$\,K & \citet{Burdge2020_ZTFJ2243} ($T_A$) \\
Polarization $\psi$           & $0.62$\,rad & $\U(0, \pi)$ & random-draw from prior \\
Ecliptic longitude $\lambda$  & $13.2423^\circ$ & $\U(0, 360)^\circ$ & \textit{Gaia} position in \citet{Burdge2020_ZTFJ2243} \\
Ecliptic latitude $\beta$     & $53.9599^\circ$ & $\arcsin\U(-1, 1)$ & \textit{Gaia} position in \citet{Burdge2020_ZTFJ2243} \\
\midrule
\multicolumn{4}{@{}l}{\textbf{ZTF\,J1749+0924} \quad partial eclipses only}\\[1pt]
Primary mass $m_1$            & $0.40\,\msun$ & derived; $[0.155, 0.435]\,\msun$ & \citet{Burdge:2020end}  \\
Secondary mass $m_2$          & $0.28\,\msun$ & derived; $[0.155, 0.435]\,\msun$ & \citet{Burdge:2020end}  \\
Chirp mass $\Mc$              & $0.290422\,\msun$ & $\U(0.13, 1.25)\,\msun$ & derived from injected $m_1, m_2$ \\
Mass ratio $q$                & $0.700000$ & $\U(0, 1)$ & derived from injected $m_1, m_2$ \\
Orbital period $P$            & $1586.03389$\,s & $\U(P_0\pm1.91\times10^{-7}\,\mathrm{d})$ & \citet{Burdge:2020end} \\
Inclination $\iota$           & $85.45^\circ$ ($\cos\iota=0.079329$) & $\cos\iota\sim\U(-1,1)$ & \citet{Burdge:2020end} \\
Distance $d$                  & $1.55$\,kpc & $\log\U(0.1, 10.0)$\,kpc & \citet{Burdge:2020end} \\
Eff.\ temperature $T_1$       & $20\,400$\,K & $\U(4\,000, 45\,000)$\,K & \citet{Burdge:2020end}  \\
Eff.\ temperature $T_2$       & $12\,000$\,K & $\U(4\,000, 45\,000)$\,K & \citet{Burdge:2020end} \\
Polarization $\psi$           & $2.84$\,rad & $\U(0, \pi)$ & random-draw from prior \\
Ecliptic longitude $\lambda$  & $267.0417^\circ$ & $\U(0, 360)^\circ$ & \textit{Gaia} position in \citet{Burdge:2020end} \\
Ecliptic latitude $\beta$     & $32.8224^\circ$ & $\arcsin\U(-1, 1)$ & \textit{Gaia} position in \citet{Burdge:2020end} \\
\midrule
\multicolumn{4}{@{}l}{\textbf{PTF\,J0533+0209} \quad ellipsoidal variation $+$ Doppler beaming (non-eclipsing, unseen companion)}\\[1pt]
Primary mass $m_1$            & $0.652\,\msun$ & derived; $[0.15, 1.40]\,\msun$ & \citet{Burdge:2019ron} ($M_A$, unseen) \\
Secondary mass $m_2$          & $0.167\,\msun$ & derived; $[0.10, 1.40]\,\msun$ & \citet{Burdge:2019ron} ($M_B$, visible) \\
Chirp mass $\Mc$              & $0.275120\,\msun$ & $\U(0.13, 1.25)\,\msun$ & derived from injected $m_1, m_2$ \\
Mass ratio $q$                & $0.256135$ & $\U(0, 1)$ & derived from injected $m_1, m_2$ \\
Radius $R_1$                  & $0.0121\,\rsun$ & $\log\U(0.004, 0.2)\,\rsun$ & assumed value, sampled freely \\
Radius ratio $R_2/R_1$        & $4.7107$ ($R_2=0.057\,\rsun$) & $\U(0.05, 20)$ & \citet{Burdge:2019ron} ($R_B$), sampled freely \\
Orbital period $P$            & $1233.97298$\,s & $\U(P_0\pm1.485\times10^{-7}\,\mathrm{d})$ & \citet{Burdge:2019ron} \\
Inclination $\iota$           & $72.0^\circ$ ($\cos\iota=0.309017$) & $\cos\iota\sim\U(-1,1)$ & \citet{Burdge:2019ron} \\
Distance $d$                  & $1.74$\,kpc & $\log\U(0.1, 10.0)$\,kpc & \citet{Burdge:2020end} (spectroscopic) \\
Eff.\ temperature $T_1$       & $8\,000$\,K & $\U(4\,000, 60\,000)$\,K & assumed (unseen companion) \\
Eff.\ temperature $T_2$       & $20\,000$\,K & $\U(4\,000, 45\,000)$\,K & \citet{Burdge:2019ron} ($T_B$) \\
Polarization $\psi$           & $1.13$\,rad & $\U(0, \pi)$ & random draw from prior \\
Ecliptic longitude $\lambda$  & $82.9097^\circ$ & $\U(0, 360)^\circ$ & \textit{Gaia} position in \citet{Burdge:2019ron} \\
Ecliptic latitude $\beta$     & $-21.1234^\circ$ & $\arcsin\U(-1, 1)$ & \textit{Gaia} position in \citet{Burdge:2019ron} \\
\midrule
\multicolumn{4}{@{}l}{\textbf{All systems}}\\[1pt]
Mid-eclipse epoch $t_0$       & $0.0$ & $\U(\pm0.05\,\mathrm{cyc}\times P_0)$ & fiducial \\
Jitter $\ln\sigma_{\mathrm{jit}}$ & $\ln(10^{-4})$ & $\U(\ln10^{-5}, \ln10^{-1})$ & fiducial \\
Sec.-eclipse offset $\Delta t_{\mathrm{R}}$ & $0.0$ & $\U(\pm3.0\,\mathrm{s})$ & fiducial \\
\end{longtable}
\endgroup
\newpage

\begin{table*}
\centering
\footnotesize
\caption{Injected values (Inj.) and posterior medians with 90\,\% credible intervals at $T_{\rm obs} = 4$\,yr for the GW-only, EM-only and joint inference (six one-orbit EM windows over the first year), for the parameters of the joint likelihood. $\iota$ is folded to $[0^\circ, 90^\circ]$ (sampled: $\cos\iota$) and $P_0$ and $t_0$ are given as offsets from the injected values. $R_1$ and $R_2/R_1$ are sampled only for the free-radius systems.}
\label{tab:posteriors_4yr}
\setlength{\tabcolsep}{2.5pt}
\renewcommand{\arraystretch}{1.22}
\begin{tabular}{l|cccc|cccc}
\hline\hline
 & \multicolumn{4}{c}{ZTF J1539+5027} & \multicolumn{4}{c}{ZTF J2243+5242} \\
\cline{2-5} \cline{6-9}
Parameter & Inj. & GW & EM & Joint & Inj. & GW & EM & Joint \\
\hline
$\mathcal{M}_c\,[M_\odot]$ & $0.3032$ & $0.3039^{+0.0033}_{-0.0034}$ & $0.3051^{+0.0040}_{-0.0035}$ & $0.3033 \pm 0.0010$ & $0.3186$ & $0.3247^{+0.0096}_{-0.0097}$ & $0.320^{+0.024}_{-0.027}$ & $0.3159^{+0.0033}_{-0.0035}$ \\
$q$ & $0.344$ & -- & $0.3443^{+0.0046}_{-0.0053}$ & $0.3427 \pm 0.0036$ & $0.909$ & -- & $0.70^{+0.28}_{-0.39}$ & $0.64 \pm 0.33$ \\
$d$ [kpc] & $2.34$ & $2.330^{+0.062}_{-0.063}$ & $2.33 \pm 0.10$ & $2.311^{+0.041}_{-0.040}$ & $2.12$ & $2.24 \pm 0.12$ & $2.80^{+0.71}_{-1.55}$ & $2.132 \pm 0.058$ \\
$\iota\,[^\circ]$ & $84.15$ & $83.98^{+0.58}_{-0.59}$ & $84.48^{+0.43}_{-0.38}$ & $84.28 \pm 0.21$ & $81.88$ & $81.26^{+0.67}_{-0.70}$ & $81.48^{+1.04}_{-0.38}$ & $81.38^{+0.44}_{-0.29}$ \\
$T_1$ [kK] & $48.9$ & -- & $50.2 \pm 2.3$ & $49.19^{+0.94}_{-0.91}$ & $16.2$ & -- & $22.5^{+6.6}_{-12.5}$ & $16.6^{+1.5}_{-1.2}$ \\
$T_2$ [kK] & $10.0$ & -- & $10.19 \pm 0.36$ & $10.04 \pm 0.16$ & $22.2$ & -- & $33^{+11}_{-20}$ & $22.9^{+2.5}_{-1.9}$ \\
$R_1\,[10^{-2}R_\odot]$ & -- & -- & -- & -- & $2.910$ & -- & $3.20^{+0.49}_{-0.47}$ & $3.27^{+0.38}_{-0.32}$ \\
$R_2/R_1$ & -- & -- & -- & -- & $1.058$ & -- & $0.89^{+0.27}_{-0.22}$ & $0.85^{+0.18}_{-0.16}$ \\
$P_0-P_{0,\rm inj}$ [ms] & $0$ & $0.010^{+0.025}_{-0.026}$ & $0.0016^{+0.0082}_{-0.0060}$ & $-0.0012 \pm 0.0041$ & $0$ & $0.041^{+0.054}_{-0.053}$ & $-0.003^{+0.032}_{-0.035}$ & $-0.005 \pm 0.013$ \\
$\Delta t_0$ [s] & $0$ & -- & $0.02^{+0.13}_{-0.16}$ & $0.03 \pm 0.14$ & $0$ & -- & $-0.04^{+0.57}_{-0.53}$ & $-0.01 \pm 0.48$ \\
$\psi$ [rad] & $1.450$ & $1.452 \pm 0.011$ & -- & $1.454^{+0.010}_{-0.011}$ & $0.620$ & $0.626 \pm 0.013$ & -- & $0.622 \pm 0.012$ \\
$\lambda\,[^\circ]$ & $205.03$ & $205.13^{+0.27}_{-0.26}$ & -- & $205.09^{+0.26}_{-0.27}$ & $13.24$ & $13.42 \pm 0.25$ & -- & $13.41 \pm 0.25$ \\
$\beta\,[^\circ]$ & $66.16$ & $65.98 \pm 0.13$ & -- & $66.05 \pm 0.11$ & $53.96$ & $54.05 \pm 0.19$ & -- & $53.97 \pm 0.18$ \\
$\Delta t_{\mathrm{R}}$ [s] & $0$ & -- & $0.22^{+0.37}_{-0.38}$ & $0.25^{+0.39}_{-0.40}$ & $0$ & -- & $0.14^{+0.44}_{-0.46}$ & $0.05 \pm 0.44$ \\
$\log_{10}\sigma_{\rm jit}$ & $-4.00$ & -- & $-3.11^{+0.41}_{-0.75}$ & $-3.96^{+1.05}_{-0.94}$ & $-4.00$ & -- & $-3.73^{+0.98}_{-1.11}$ & $-3.92^{+1.10}_{-0.97}$ \\
\hline\hline
 & \multicolumn{4}{c}{ZTF J1749+0924} & \multicolumn{4}{c}{PTF J0533+0209} \\
\cline{2-5} \cline{6-9}
Parameter & Inj. & GW & EM & Joint & Inj. & GW & EM & Joint \\
\hline
$\mathcal{M}_c\,[M_\odot]$ & $0.2904$ & $0.217^{+0.103}_{-0.066}$ & $0.286^{+0.043}_{-0.036}$ & $0.281^{+0.037}_{-0.023}$ & $0.2751$ & $0.40^{+0.27}_{-0.23}$ & $0.57^{+0.44}_{-0.33}$ & $0.34^{+0.15}_{-0.12}$ \\
$q$ & $0.700$ & -- & $0.72^{+0.18}_{-0.17}$ & $0.68^{+0.23}_{-0.12}$ & $0.256$ & -- & $0.57^{+0.37}_{-0.39}$ & $0.39^{+0.43}_{-0.23}$ \\
$d$ [kpc] & $1.55$ & $1.15^{+3.22}_{-0.77}$ & $1.41^{+0.93}_{-0.83}$ & $1.30^{+0.83}_{-0.50}$ & $1.74$ & $4.6^{+4.8}_{-3.5}$ & $3.2^{+2.3}_{-2.1}$ & $2.8^{+1.7}_{-1.4}$ \\
$\iota\,[^\circ]$ & $85.45$ & $69^{+20}_{-50}$ & $85.47^{+0.52}_{-0.31}$ & $85.38^{+0.59}_{-0.25}$ & $72.00$ & $55^{+17}_{-35}$ & $71^{+17}_{-30}$ & $64^{+10}_{-16}$ \\
$T_1$ [kK] & $20.4$ & -- & $18.5^{+12.9}_{-9.6}$ & $17.0^{+11.9}_{-6.0}$ & $8.0$ & -- & $35^{+23}_{-28}$ & $26^{+30}_{-20}$ \\
$T_2$ [kK] & $12.0$ & -- & $11.1^{+5.4}_{-4.7}$ & $10.5^{+5.1}_{-2.9}$ & $20.0$ & -- & $25^{+18}_{-19}$ & $28^{+15}_{-14}$ \\
$R_1\,[10^{-2}R_\odot]$ & -- & -- & -- & -- & $1.210$ & -- & $0.87^{+1.35}_{-0.41}$ & $0.70^{+2.02}_{-0.28}$ \\
$R_2/R_1$ & -- & -- & -- & -- & $4.711$ & -- & $11.0^{+7.3}_{-7.0}$ & $10.2^{+7.9}_{-7.8}$ \\
$P_0-P_{0,\rm inj}$ [ms] & $0$ & $6.0^{+2.6}_{-5.7}$ & $-0.023^{+0.038}_{-0.033}$ & $-0.026^{+0.036}_{-0.033}$ & $0$ & $0.01^{+0.69}_{-0.64}$ & $-0.00^{+0.29}_{-0.23}$ & $-0.11^{+0.17}_{-0.14}$ \\
$\Delta t_0$ [s] & $0$ & -- & $0.18^{+0.39}_{-0.42}$ & $0.24^{+0.47}_{-0.48}$ & $0$ & -- & $0.8 \pm 2.7$ & $1.2^{+2.4}_{-2.3}$ \\
$\psi$ [rad] & $2.840$ & $1.5^{+1.5}_{-1.4}$ & -- & $2.92^{+0.18}_{-2.89}$ & $1.130$ & $1.07^{+0.28}_{-0.31}$ & -- & $1.048^{+0.114}_{-0.089}$ \\
$\lambda\,[^\circ]$ & $267.04$ & $271^{+20}_{-146}$ & -- & $273^{+12}_{-13}$ & $82.91$ & $84.8^{+3.3}_{-3.2}$ & -- & $85.2^{+3.3}_{-3.4}$ \\
$\beta\,[^\circ]$ & $32.82$ & $31^{+51}_{-113}$ & -- & $33^{+11}_{-22}$ & $-21.12$ & $-19.7^{+7.0}_{-5.9}$ & -- & $-20.2^{+6.5}_{-5.7}$ \\
$\Delta t_{\mathrm{R}}$ [s] & $0$ & -- & $0.21^{+0.78}_{-0.75}$ & $0.14^{+0.75}_{-0.76}$ & $0$ & -- & $-0.1^{+2.7}_{-2.5}$ & $0.6^{+2.1}_{-3.1}$ \\
$\log_{10}\sigma_{\rm jit}$ & $-4.00$ & -- & $-3.33^{+0.51}_{-1.15}$ & $-3.72^{+0.84}_{-1.10}$ & $-4.00$ & -- & $-4.07^{+1.10}_{-0.85}$ & $-3.62^{+0.75}_{-1.13}$ \\
\hline
\end{tabular}
\end{table*}

\twocolumn
\section{Impact of metallicity of the CO-core mass-radius relation}\label{app:metallicity}

\begin{figure}
    \centering
    \includegraphics[width=\columnwidth]{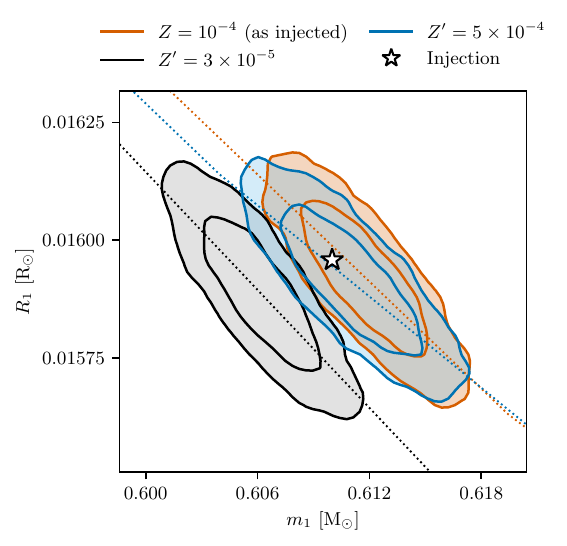}
    \caption{Joint posteriors of the primary of ZTF~J1539+5027 in the mass–radius plane at $T_{\rm obs}=4$ yr, recovered from the same data with the CO relation at $Z=10^{-4}$ (orange, as injected), $3\times10^{-5}$ (black) and $5\times10^{-4}$ (blue). Contours enclose 68\% and 95\% of the posterior. Dotted lines show the CO mass–radius relation assumed in each analysis, evaluated at the median $T_1$ of that analysis. Only the $Z=10^{-4}$ relation was used to simulate the data. The star marks the injected values.}
    \label{fig:metallicity_shift}
\end{figure}

The CO sequences of \citet{Althaus_2015} are computed for the progenitor metallicities, $Z = 3\times10^{-5}$, $10^{-4}$ and $5\times10^{-4}$, and we fix $Z = 10^{-4}$ in injection and recovery (Table~\ref{tab:injections_all}). Only the EM-only and joint analyses of ZTF~J1539+5027 depend on this choice. The He-core sequences of \citet{Althaus_2013} have no metallicity axis. To quantify how strongly our results depend on the adopted metallicity, we re-analyze the data of the simulated
ZTF~J1539+5027 binary at $T_{\rm obs} = 4$~yr, injected with the CO relation at $Z = 10^{-4}$, with the relation at $Z' = 3 \times 10^{-5}$ and $Z' = 5 \times 10^{-4}$. Other settings remain unchanged so that all three analyses use the same data and noise realization. Table~\ref{tab:metallicity} and Figure~\ref{fig:metallicity_shift} show the resulting shifts of the joint posterior.\\ 
For $Z' = 3\times10^{-5}$, the primary mass is lowered by $0.0056\,M_\odot$ ($0.9\,\%$), and the secondary mass and the mass ratio are raised by $0.0014\,M_\odot$ and $0.0055$, respectively. Both temperatures increase about roughly $1\,\%$. For $Z' = 5\times10^{-4}$ the shifts are about seven times smaller, because at the mass and temperature of the primary this sequence lies much closer to the $Z = 10^{-4}$ one. Its radius is smaller by only $0.3\,\%$, compared with $1.9\,\%$ for $Z' = 3\times10^{-5}$. The chirp mass and the distance are essentially unaffected, because the orbital timing and the GW amplitude constrain them independently of the mass-radius relation. For $Z' = 3\times10^{-5}$, the inclination changes by $0.08^\circ$. The metallicity of the CO relation is a systematic comparable to the statistical uncertainty of the component masses in our base case, and it would dominate for a longer or more precise photometric campaign. 

\begin{table}[h!]
\caption{Shift of the posterior medians of ZTF~J1539+5027 in the joint GW+EM analysis at $T_{\rm obs} = 4$\,yr. The data were injected with the CO mass--radius relation at $Z = 10^{-4}$ and re-analyzed with the relation at $Z'$. Each entry is the median of the posterior obtained at $Z'$ minus the median obtained at $Z = 10^{-4}$, with the relative change in brackets.}
\label{tab:metallicity}
\centering
\small
\setlength{\tabcolsep}{3pt}
\begin{tabular}{llcc}
\hline\hline
 & & \multicolumn{2}{c}{$\Delta\theta$} \\
\cline{3-4}
Parameter & Injected & $Z' = 3\times10^{-5}$ & $Z' = 5\times10^{-4}$ \\ \hline
$m_1$ [$M_\odot$] & $0.610$ & $-0.0056$ ($-0.9\,\%$) & $-0.00076$ ($-0.1\,\%$) \\
$m_2$ [$M_\odot$] & $0.210$ & $+0.0014$ ($+0.7\,\%$) & $+0.00019$ ($+0.1\,\%$) \\
$q$ & $0.344$ & $+0.0055$ ($+1.6\,\%$) & $+0.00076$ ($+0.2\,\%$) \\
$T_1$ [kK] & $48.9$ & $+0.45$ ($+0.9\,\%$) & $+0.056$ ($+0.1\,\%$) \\
$T_2$ [kK] & $10.0$ & $+0.067$ ($+0.7\,\%$) & $+0.0084$ ($+0.1\,\%$) \\
$\iota$ [$^\circ$] & $84.15$ & $+0.082$ ($+0.1\,\%$) & $+0.012$ ($<0.1\,\%$) \\
$\mathcal{M}_{\rm c}$ [$M_\odot$] & $0.3032$ & $-0.00013$ ($<0.1\,\%$) & $-2\times10^{-5}$ ($<0.1\,\%$) \\
$d$ [kpc] & $2.34$ & $+0.0014$ ($+0.1\,\%$) & $-0.00018$ ($<0.1\,\%$) \\
\hline
\end{tabular}
\end{table}

\section{Impact of the phase coupling}\label{app:phase_coupling}

The coupling introduced in Sec.~\ref{sec:joint} ties both messengers to follow a single orbital clock through shared parameters. This enters the GW model in two places. First, the GW frequency is not an independent quantity but follows from the orbital period through $f_0 = 2/P$, and second, the initial phase $\Phi_0$ is fixed by the mid-eclipse epoch through Eq.~(\ref{eq:phi0}). To quantify what each choice is worth, we repeat the GW-only analysis of the simulated binary ZTF~J1539+5027 three times, varying only how much the light curve is allowed to tell LISA:

\begin{enumerate}
    \item neither $P$ nor $t_0$ are supplied and LISA determines the frequency and phase itself, 
    \item the period is supplied and $f_0 = 2/P$ is fixed by the light curve, while the phase remains free, and 
    \item the period and the epoch are supplied and $\Phi_0$ is fixed as well through Eq.~(\ref{eq:phi0}). This configuration is used in this work. 
\end{enumerate}

In all three cases the likelihood is that of the GW data alone so the light curve contributes no direct information on $\mathcal{M}_c$, which the model only accesses through $\dot{f}$. The optical constraints enter through the priors only: at every sample $P$ sets $f_0 = 2/P$ and $t_0$ sets $\Phi_0$ through Eq.~(\ref{eq:phi0}), and both are passed to the GW waveform generator. The comparison concerns only the GW determination of $\mathcal{M}_c$, which the eclipse timing dominates throughout. These simulations use instrumental noise only. At the GW frequency of ZTF~J1539+5027, the Galactic foreground of \citet{Robson:2018ifk} changes the SNR less than $0.3\,\%$ for $T_{\rm obs} = 1$~yr, so the results apply equally to the foreground-included analyses reported in the main article. 

\begin{figure}
    \centering
    \includegraphics[width=\columnwidth]{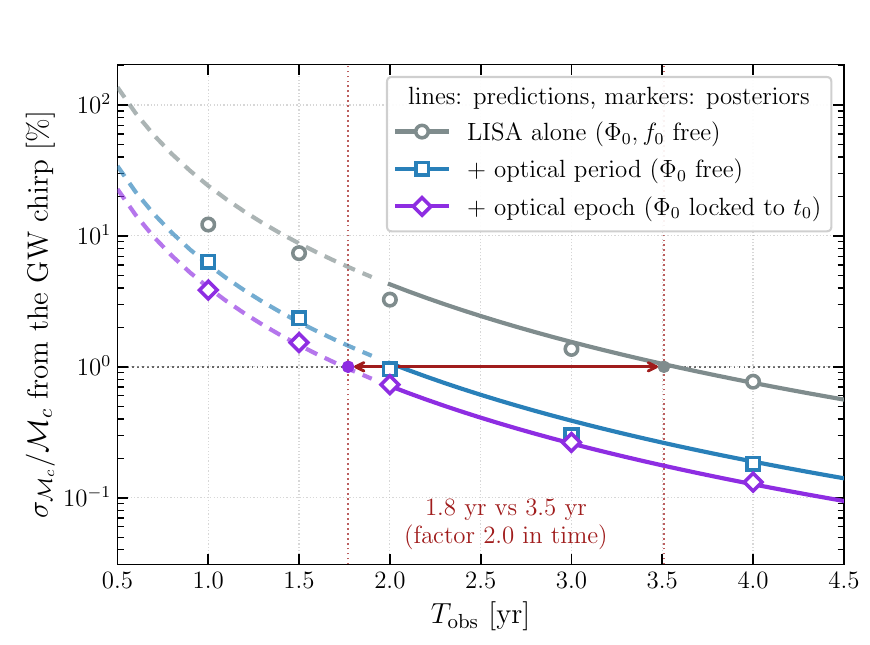}
    \caption{Chirp mass precision from the frequency drift $\dot{f}$ against LISA observation time, for three levels of optical timing information: none (grey circles), the period only (blue squares), and period with mid-eclipse epoch (violet diamonds), the last being the coupling of Eq.~(\ref{eq:phi0}). Color and marker shape identify the setting. Markers represent nested-sampling parameter estimation simulations on a noise-less injection. Lines are the corresponding analytic prediction from the phase model, drawn dashed below $2$~yr where $\dot{f}$ is unresolved and the prediction does not hold. The arrow marks the factor of two in observing time at the one-per-cent precision level of the chirp mass.}
    \label{fig:phase_coupling}
\end{figure}

Figure~\ref{fig:phase_coupling} shows that at $T_{\rm obs} = 4$~yr, the three settings give $\sigma_{\mathcal{M}_c}/\mathcal{M}_c = 0.77\,\%$, $0.18\,\%$ and $0.13\,\%$. Supplying the period reduces the uncertainty by a factor of $4.23$, and supplying both by a factor of $5.83$. These factors follow from the shape of the phase model. In Eq.~(\ref{eq:phase_evol}), the phase is a sum of a constant, a linear and a quadratic term. Over a finite observation time these are hard to disentangle so a slow quadratic drift can be closely reproduced by a small shift in the phase together with a slightly different constant frequency. Consequently, the fit cannot separate them cleanly, and $\dot{f}$ is left carrying the uncertainty of all three. Fixing $\Phi_0$ and $f_0$ from the light curve removes that ambiguity. The size of the overlap can be computed from the covariance of the phase parameters and can be obtained by inverting their Fisher matrix. This gives $\sigma_{\dot{f}}$ smaller by $3/2$ when $\Phi_0$ is fixed, by $4$ when $f_0$ is fixed, and by $6$ when both are. The phase leverage in turn grows as $T_{\rm obs}^{2}$ while the SNR grows as $T_{\rm obs}^{1/2}$, so $\sigma_{\mathcal{M}_c} \propto T_{\rm obs}^{-5/2}$ and a factor of $6$ in precision is a factor of $6^{2/5} \simeq 2$ in observing time. Equivalently, LISA reaches a $1$\% chirp-mass precision after $1.8$~yr with the orbital clock supplied and $3.5$~yr without it. Below $\sim1.5$~yr the settings converge because $\dot{f}$ is not yet measured and the chirp-mass posterior is set by its prior rather than by the data. 

\section{Validation}\label{app:validation}

To verify that the joint inference returns statistically calibrated posteriors, we perform a pp-analysis for each of the four simulated binaries. If the injections are drawn from the prior used in the inference, the posterior quantile of the injected value is uniformly distributed, so a fraction $p$ of the injections should fall within the credible interval of level $p$, and the pp-curve should follow the diagonal.

For each binary we draw $100$ injections from a prior narrowed around the values of Table~\ref{tab:systems}, since the full priors (Table~\ref{tab:injections_all}) would mostly yield non-eclipsing systems or masses outside the mass--radius grids. We draw $\mathcal{M}_c$ within $\pm10$\,\%, $q$ within $\pm0.1$, $T_{1,2}$ within $\pm20$\,\%, $d$ log-uniformly within $[0.7, 1.4]$ times its injected value, $\cos\iota$ uniformly with $\iota$ within $\pm4^\circ$, and $\sigma_{\rm jit}$ log-uniformly in $[10^{-5}, 10^{-3}]$. For PTF~J0533+0209, which lies just below its grazing limit, $\iota$ is drawn in $[64^\circ, 72^\circ]$ so that the injections remain non-eclipsing. For the two binaries analyzed in free-radius mode, ZTF~J2243+5242 and PTF~J0533+0209, $\ln R_1$ and $R_2/R_1$ are drawn within $\pm15$ and $\pm10$\,\%. All other parameters follow the priors of Table~\ref{tab:injections_all}. Each injection has its own GW noise, photometric noise and calibration factor, and follows the noise model of the main analysis (Sec.~\ref{sec:simdata}) at $T_{\rm obs}=4$~yr: LISA instrumental noise plus the Galactic foreground of \citet{Robson:2018ifk}, in both the simulated data and the likelihood, and a photometric uncertainty of $1$\,\% per point. For this validation, we simulate twelve one-orbit EM windows spread evenly over the four years. Each injection is analyzed jointly (Eq.~\ref{eq:joint_like}) with \textsc{dynesty} using $n_{\rm live}=1024$ to keep the computational cost of the 400 simulations reasonable.

\begin{figure*}
    \centering
    \includegraphics[width=\textwidth]{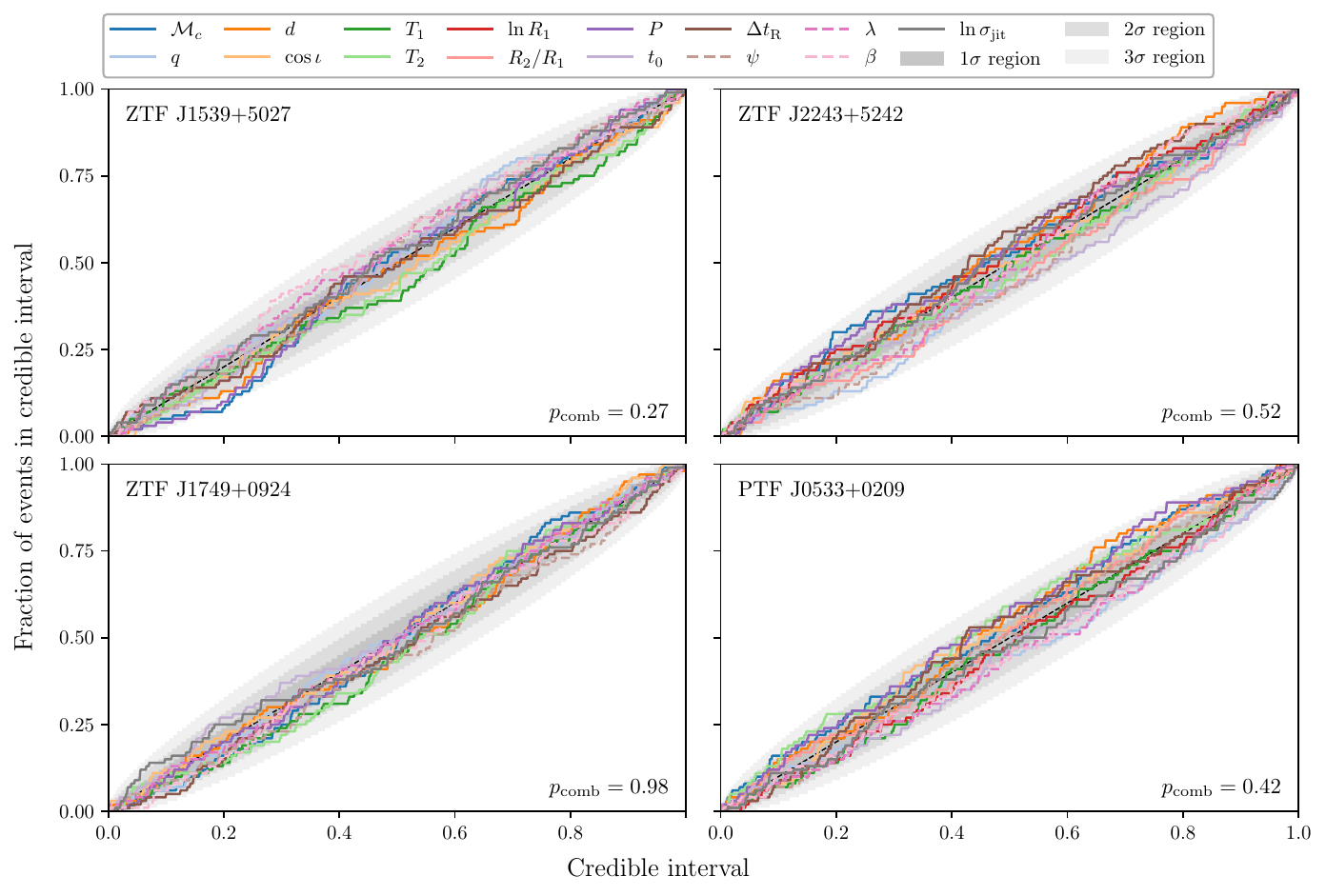}
    \caption{Results of $100$ injections drawn from the prior for the joint GW+EM inference for the four simulated binaries at $T_{\rm obs}=4$~yr of GW data and $12$ EM observing windows equally distributed over the same baseline. Each curve shows, for one sampled parameter, the fraction of injections whose injected value lies within the credible interval of a given level. The black dashed line marks the expectation for calibrated posteriors, and the shaded regions the $1\sigma$, $2\sigma$ and $3\sigma$ ranges. The radius parameters $\ln R_1$ and $R_2/R_1$ (red and pink) are sampled only for ZTF~J2243+5242 and PTF~J0533+0209, which are analyzed in free-radius mode. For the other two binaries the radii follow from the mass--radius relations, so these curves are absent.}
    \label{fig:pp}
\end{figure*}

Figure~\ref{fig:pp} shows the pp curves. We test each curve against the diagonal with a Kolmogorov-Smirnov test and combine the per-parameter $p$-values of each binary with Fisher's method, which is approximate here since the parameters are correlated. For calibrated posteriors the combined $p$-value is uniformly distributed between $0$ and $1$, so only small values below $0.05$ would indicate miscalibration. The combined $p$-values are $0.27$ (ZTF~J1539+5027), $0.52$ (ZTF~J2243+5242), $0.98$ (ZTF~J1749+0924) and $0.42$ (PTF~J0533+0209), so none of the binaries shows evidence for miscalibration. The brief excursion of $\mathcal{M}_c$ for ZTF~J1539+5027 beyond the $3\sigma$ band ($p = 0.07$) is still consistent with chance. 

Since injection and recovery use the same forward model, the pp test verifies the sampler, the likelihood and the prior implementation, but not whether the model itself describes real binaries. Systematic errors from model assumptions are assessed separately, e.g. for the mass--radius relation in Appendix~\ref{app:metallicity}. The test is also restricted to the narrowed prior around each reference system. Within these limits, the joint inference is statistically calibrated for all four binaries.

\bibliographystyle{aa}
\bibliography{references}

@article{Burdge:2019hgl,
    author = "Burdge, Kevin B. and others",
    title = "{General relativistic orbital decay in a seven-minute-orbital-period eclipsing binary system}",
    eprint = "1907.11291",
    archivePrefix = "arXiv",
    primaryClass = "astro-ph.SR",
    doi = "10.1038/s41586-019-1403-0",
    journal = "Nature",
    volume = "571",
    number = "7766",
    pages = "528--531",
    year = "2019"
}

@article{gaia_dr3,
	author = {{Gaia Collaboration} and {Vallenari, A.} and others},
	title = {{Gaia} Data Release 3 - Summary of the content and survey properties},
	journal = {A\&A},
	year = 2023,
	volume = 674,
	pages = {A1},
	DOI = {10.1051/0004-6361/202243940},
}

@article{Robson:2018svj,
    author = "Robson, Travis and Cornish, Neil J. and Tamanini, Nicola and Toonen, Silvia",
    title = "{Detecting hierarchical stellar systems with LISA}",
    eprint = "1806.00500",
    archivePrefix = "arXiv",
    primaryClass = "gr-qc",
    doi = "10.1103/PhysRevD.98.064012",
    journal = "Phys. Rev. D",
    volume = "98",
    number = "6",
    pages = "064012",
    year = "2018"
}

@article{Katz:2022izt,
    author = "Katz, Michael L. and Danielski, Camilla and Karnesis, Nikolaos and Korol, Valeriya and Tamanini, Nicola and Cornish, Neil J. and Littenberg, Tyson B.",
    title = "{Bayesian characterization of circumbinary sub-stellar objects with LISA}",
    eprint = "2205.03461",
    archivePrefix = "arXiv",
    primaryClass = "astro-ph.EP",
    doi = "10.1093/mnras/stac2555",
    journal = "Mon. Not. Roy. Astron. Soc.",
    volume = "517",
    number = "1",
    pages = "697--711",
    year = "2022"
}

@article{Cornish:2007if,
    author = "Cornish, Neil J. and Littenberg, Tyson B.",
    title = "{Tests of Bayesian Model Selection Techniques for Gravitational Wave Astronomy}",
    eprint = "0704.1808",
    archivePrefix = "arXiv",
    primaryClass = "gr-qc",
    doi = "10.1103/PhysRevD.76.083006",
    journal = "Phys. Rev. D",
    volume = "76",
    pages = "083006",
    year = "2007"
}

@software{GBGPU_software,
  author    = {Katz, Michael and Dubois, Mathieu and Tauraso, Michael},
  title     = {{mikekatz04/GBGPU: v1.1.14}},
  version   = {v1.1.14},
  publisher = {Zenodo},
  year      = {2025},
  month     = aug,
  doi       = {10.5281/zenodo.16999246},
  url       = {https://doi.org/10.5281/zenodo.16999246}
}

@techreport{LISASciRD2018,
  author      = {{LISA Science Study Team}},
  title       = {{LISA Science Requirements Document}},
  institution = {ESA},
  number      = {ESA-L3-EST-SCI-RS-001},
  year        = {2018},
  note        = {Version 1.0}
}

@article{Babak2021,
  author  = {{Babak}, S. and {Hewitson}, M. and {Petiteau}, A.},
  title   = {{LISA Sensitivity and SNR Calculations}},
  journal = {arXiv e-prints},
  year    = {2021},
  eprint  = {2108.01167},
  note    = {LISA-LCST-SGS-TN-001}
}

@article{Shporer2017,
  author  = {{Shporer}, A.},
  title   = {The Astrophysics of Visible-light Orbital Phase Curves in the Space Age},
  journal = {PASP},
  volume  = {129},
  number = {977},
  pages   = {072001},
  year    = {2017}
}

@article{FaiglerMazeh_2011,
    author = {Faigler, S. and Mazeh, T.},
    title = {Photometric detection of non-transiting short-period low-mass companions through the beaming, ellipsoidal and reflection effects in Kepler and CoRoT light curves},
    journal = {Monthly Notices of the Royal Astronomical Society},
    volume = {415},
    number = {4},
    pages = {3921-3928},
    year = {2011},
    month = {08},
}

@software{jaxoplanet,
  author       = {Soichiro Hattori and
                  Lionel Garcia and
                  Catriona Murray and
                  Jiayin Dong and
                  Shashank Dholakia and
                  David Degen and
                  Daniel Foreman-Mackey},
  title        = {{exoplanet-dev/jaxoplanet: Astronomical time series analysis with JAX}},
  month        = mar,
  year         = 2024,
  publisher    = {Zenodo},
  version      = {v0.0.2},
  doi          = {10.5281/zenodo.10736936},
  url          = {https://doi.org/10.5281/zenodo.10736936}
}

@article{Agol_2020,
   title={Analytic Planetary Transit Light Curves and Derivatives for Stars with Polynomial Limb Darkening},
   volume={159},
   number={3},
   journal={The Astronomical Journal},
   publisher={American Astronomical Society},
   author={Agol, Eric and Luger, Rodrigo and Foreman-Mackey, Daniel},
   year={2020},
   month=Feb, pages={123} }

@ARTICLE{Zucker_2007,
  author  = {Zucker, S. and Mazeh, T. and Alexander, T.},
  title   = {Beaming Binaries: A New Observational Category of Photometric Binary Stars},
  journal = {\apj},
  year    = {2007},
  volume  = {670},
  number  = {2},
  pages   = {1326},
  doi     = {10.1086/521389}
}

@ARTICLE{Wilson1990,
  author  = {Wilson, R.~E.},
  title   = {Accuracy and Efficiency in the Binary Star Reflection Effect},
  journal = {\apj},
  year    = {1990},
  volume  = {356},
  pages   = {613},
  doi     = {10.1086/150986}
}

@article{Althaus_2015,
   title={White dwarf evolutionary sequences for low-metallicity progenitors: The impact of third dredge-up},
   volume={576},
   journal={Astronomy \& Astrophysics},
   publisher={EDP Sciences},
   author={Althaus, Leandro G. and Camisassa, María E. and Miller Bertolami, Marcelo M. and Córsico, Alejandro H. and García–Berro, Enrique},
   year={2015},
   month=Mar, pages={A9} }

@article{Althaus_2013,
   title={New evolutionary sequences for extremely low-mass white dwarfs: Homogeneous mass and age determinations and asteroseismic prospects ⋆⋆⋆},
   volume={557},
   journal={Astronomy \& Astrophysics},
   publisher={EDP Sciences},
   author={Althaus, Leandro G. and Miller Bertolami, Marcelo M. and Córsico, Alejandro H.},
   year={2013},
   month=Aug, pages={A19} }

@article{Speagle:2019ivv,
    author = "Speagle, Joshua S.",
    title = "{dynesty: a dynamic nested sampling package for estimating Bayesian posteriors and evidences}",
    eprint = "1904.02180",
    archivePrefix = "arXiv",
    primaryClass = "astro-ph.IM",
    doi = "10.1093/mnras/staa278",
    journal = "Mon. Not. Roy. Astron. Soc.",
    volume = "493",
    number = "3",
    pages = "3132--3158",
    year = "2020"
}

@article{Skilling:2006gxv,
      author         = "Skilling, John",
      title          = "{Nested sampling for general Bayesian computation}",
      journal        = "Bayesian Analysis",
      volume         = "1",
      year           = "2006",
      number         = "4",
      pages          = "833-859",
      doi            = "10.1214/06-BA127"
}

@article{LISA:2024hlh,
    author = "Colpi, Monica and others",
    collaboration = "LISA",
    title = "{LISA Definition Study Report}",
    eprint = "2402.07571",
    archivePrefix = "arXiv",
    primaryClass = "astro-ph.CO",
    month = "2",
    year = "2024"
}

@article{Kupfer2018,
  author  = {Kupfer, T. and Korol, V. and Shah, S. and Nelemans, G. and Marsh, T.~R. and Ramsay, G. and Groot, P.~J. and Steeghs, D.~T.~H. and Rossi, E.~M.},
  title   = {{LISA} verification binaries with updated distances from {Gaia} Data Release 2},
  journal = {MNRAS},
  year    = {2018},
  volume  = {480},
  number  = {1},
  pages   = {302--309},
  doi     = {10.1093/mnras/sty1545},
  eprint  = {1805.00482},
  archivePrefix = {arXiv},
  primaryClass = {astro-ph.SR},
}

@article{Nelemans2001a,
  author  = {{Nelemans}, G. and {Portegies Zwart}, S.~F. and
             {Verbunt}, F. and {Yungelson}, L.~R.},
  title   = {{Population synthesis for double white dwarfs. II.
             Semi-detached systems: AM CVn stars}},
  journal = {A\&A},
  volume  = {368},
  pages   = {939--949},
  year    = {2001},
  eprint  = {astro-ph/0101123}
}

@article{Nelemans:2009hy,
    author = "Nelemans, Gijs",
    editor = "Lobo, Alberto and Sopuerta, Carlos F.",
    title = "{The Galactic Gravitational wave foreground}",
    eprint = "0901.1778",
    archivePrefix = "arXiv",
    primaryClass = "astro-ph.SR",
    doi = "10.1088/0264-9381/26/9/094030",
    journal = "Class. Quant. Grav.",
    volume = "26",
    pages = "094030",
    year = "2009"
}

@article{Nelemans2001b,
  author  = {{Nelemans}, G. and {Yungelson}, L.~R. and
             {Portegies Zwart}, S.~F.},
  title   = {{The gravitational wave signal from the Galactic disk
             population of binaries containing two compact objects}},
  journal = {A\&A},
  volume  = {375},
  pages   = {890--898},
  year    = {2001},
  doi     = {10.1051/0004-6361:20010683},
  eprint  = {astro-ph/0105221}
}

@article{Nelemans2001c,
  author  = {{Nelemans}, G. and {Yungelson}, L.~R. and
             {Portegies Zwart}, S.~F. and {Verbunt}, F.},
  title   = {{Population synthesis for double white dwarfs. I.
             Close detached systems}},
  journal = {A\&A},
  volume  = {365},
  pages   = {491--507},
  year    = {2001},
  doi     = {10.1051/0004-6361:20000147},
  eprint  = {astro-ph/0010457}
}

@article{Nissanke_2012eh,
    author = "Nissanke, Samaya and Vallisneri, Michele and Nelemans, Gijs and Prince, Thomas A.",
    title = "{Gravitational-wave emission from compact Galactic binaries}",
    eprint = "1201.4613",
    archivePrefix = "arXiv",
    primaryClass = "astro-ph.GA",
    doi = "10.1088/0004-637X/758/2/131",
    journal = "Astrophys. J.",
    volume = "758",
    pages = "131",
    year = "2012"
}

@article{Korol2017,
  author  = {{Korol}, V. and {Rossi}, E.~M. and {Groot}, P.~J. and {Nelemans}, G. and {Toonen}, S. and {Brown}, A.~G.~A.},
  title   = {{Prospects for detection of detached double white dwarf binaries with Gaia, LSST and LISA}},
  journal = {MNRAS},
  volume  = {470},
  number  = {2},
  pages   = {1894--1910},
  year    = {2017},
  doi     = {10.1093/mnras/stx1285},
  eprint  = {1703.02555}
}

@article{Lamberts2019,
  author  = {{Lamberts}, A. and {Blunt}, S. and {Littenberg}, T.~B. and {Garrison-Kimmel}, S. and {Kupfer}, T. and {Sanderson}, R.~E.},
  title   = {{Predicting the LISA white dwarf binary population in the
             Milky Way with cosmological simulations}},
  journal = {MNRAS},
  volume  = {490},
  pages   = {5888},
  year    = {2019},
  eprint  = {1907.00014}
}

@article{Breivik_2019lmt,
    author = "Breivik, Katelyn and others",
    title = "{COSMIC Variance in Binary Population Synthesis}",
    eprint = "1911.00903",
    archivePrefix = "arXiv",
    primaryClass = "astro-ph.HE",
    doi = "10.3847/1538-4357/ab9d85",
    journal = "Astrophys. J.",
    volume = "898",
    number = "1",
    pages = "71",
    year = "2020"
}

@article{Korol2022,
  author  = {{Korol}, V. and {Hallakoun}, N. and {Toonen}, S. and {Karnesis}, N.},
  title   = {{Observationally driven Galactic double white dwarf population for LISA}},
  journal = {MNRAS},
  volume  = {511},
  number  = {4},
  pages   = {5936--5947},
  year    = {2022},
  eprint  = {2109.10972}
}

@article{Ruiter_2007xx,
    author = "Ruiter, Ashley J. and Belczynski, Krzysztof and Benacquista, Matthew and Larson, Shane L. and Williams, Gabriel",
    title = "{The LISA Gravitational Wave Foreground: A Study of Double White Dwarfs}",
    eprint = "0705.3272",
    archivePrefix = "arXiv",
    primaryClass = "astro-ph",
    doi = "10.1088/0004-637X/717/2/1006",
    journal = "Astrophys. J.",
    volume = "717",
    pages = "1006--1021",
    year = "2010"
}

@article{Perego:2025aak,
    author = "Perego, Alice and Lamberts, Astrid and Schultheis, Mathias and Christensen, Nelson",
    title = "{Towards systematic searches for LISA white dwarf binaries with multiband photometry}",
    eprint = "2509.09348",
    archivePrefix = "arXiv",
    primaryClass = "astro-ph.HE",
    doi = "10.1051/0004-6361/202556494",
    journal = "Astron. Astrophys.",
    volume = "701",
    pages = "L6",
    year = "2025"
}

@article{Littenberg:2012vs,
    author = "Littenberg, Tyson B. and Larson, Shane L. and Nelemans, Gijs and Cornish, Neil J.",
    title = "{Prospects for observing ultra-compact binaries with space-based gravitational wave interferometers and optical telescopes}",
    eprint = "1207.4848",
    archivePrefix = "arXiv",
    primaryClass = "astro-ph.IM",
    doi = "10.1093/mnras/sts507",
    journal = "Mon. Not. Roy. Astron. Soc.",
    volume = "429",
    pages = "2361",
    year = "2013"
}

@article{Stroeer:2006rx,
    author = "Stroeer, Alexander and Vecchio, A.",
    editor = "Diaz, M. and Mohanty, S.",
    title = "{The LISA verification binaries}",
    eprint = "astro-ph/0605227",
    archivePrefix = "arXiv",
    doi = "10.1088/0264-9381/23/19/S19",
    journal = "Class. Quant. Grav.",
    volume = "23",
    pages = "S809--S818",
    year = "2006"
}

@article{Kupfer:2023nqx,
    author = "Kupfer, Thomas and others",
    title = "{LISA Galactic Binaries with Astrometry from Gaia DR3}",
    eprint = "2302.12719",
    archivePrefix = "arXiv",
    primaryClass = "astro-ph.SR",
    doi = "10.3847/1538-4357/ad2068",
    journal = "Astrophys. J.",
    volume = "963",
    number = "2",
    pages = "100",
    year = "2024"
}

@article{Littenberg2018,
  author  = {{Littenberg}, T.~B.},
  title   = {{Gravitational wave sources as timing references for LISA data}},
  journal = {Phys. Rev. D},
  volume  = {98},
  number  = {4},
  pages   = {043008},
  year    = {2018},
  doi     = {10.1103/PhysRevD.98.043008},
  eprint  = {1805.03589}
}

@article{Savalle:2022xpv,
    author = "Savalle, Etienne and Gair, Jonathan and Speri, Lorenzo and Babak, Stanislav",
    title = "{Assessing the impact of instrumental calibration uncertainty on LISA science}",
    eprint = "2204.13405",
    archivePrefix = "arXiv",
    primaryClass = "gr-qc",
    doi = "10.1103/PhysRevD.106.022003",
    journal = "Phys. Rev. D",
    volume = "106",
    number = "2",
    pages = "022003",
    year = "2022"
}

@article{Littenberg:2024bso,
    author = "Littenberg, Tyson B. and Lali, Ananthu K.",
    title = "{Have Any LISA Verification Binaries Been Found?}",
    eprint = "2404.03046",
    archivePrefix = "arXiv",
    primaryClass = "astro-ph.HE",
    doi = "10.3847/1538-4357/ad9b8f",
    journal = "Astrophys. J.",
    volume = "994",
    number = "2",
    pages = "152",
    year = "2025"
}

@article{Gaia:2016zol,
    author = "Prusti, T. and others",
    collaboration = "Gaia",
    title = "{The Gaia Mission}",
    eprint = "1609.04153",
    archivePrefix = "arXiv",
    primaryClass = "astro-ph.IM",
    doi = "10.1051/0004-6361/201629272",
    journal = "Astron. Astrophys.",
    volume = "595",
    number = "Gaia Data Release 1",
    pages = "A1",
    year = "2016"
}

@article{LSSTScience:2009jmu,
    author = "Abell, Paul A. and others",
    collaboration = "LSST Science, LSST Project",
    title = "{LSST Science Book, Version 2.0}",
    eprint = "0912.0201",
    archivePrefix = "arXiv",
    primaryClass = "astro-ph.IM",
    reportNumber = "FERMILAB-TM-2495-A, SLAC-R-1031",
    doi = "10.2172/1156415",
    month = "12",
    year = "2009"
}

@article{Burdge:2020end,
    author = "Burdge, Kevin B. and others",
    title = "{A systematic search of Zwicky Transient Facility data for ultracompact binary LISA-detectable gravitational-wave sources}",
    eprint = "2009.02567",
    archivePrefix = "arXiv",
    primaryClass = "astro-ph.SR",
    doi = "10.3847/1538-4357/abc261",
    journal = "Astrophys. J.",
    volume = "905",
    number = "1",
    pages = "32",
    year = "2020"
}

@article{Robson:2018ifk,
    author = "Robson, Travis and Cornish, Neil J. and Liu, Chang",
    title = "{The construction and use of LISA sensitivity curves}",
    eprint = "1803.01944",
    archivePrefix = "arXiv",
    primaryClass = "astro-ph.HE",
    doi = "10.1088/1361-6382/ab1101",
    journal = "Class. Quant. Grav.",
    volume = "36",
    number = "10",
    pages = "105011",
    year = "2019"
}

@article{Blaut:2009si,
    author = "Blaut, Arkadiusz and Babak, Stanislav and Krolak, Andrzej",
    title = "{Mock LISA Data Challenge for the galactic white dwarf binaries}",
    eprint = "0911.3020",
    archivePrefix = "arXiv",
    primaryClass = "gr-qc",
    doi = "10.1103/PhysRevD.81.063008",
    journal = "Phys. Rev. D",
    volume = "81",
    pages = "063008",
    year = "2010"
}

@article{Brown2011, 
  author  = {{Brown}, W.~R. and {Kilic}, M. and {Hermes}, J.~J. and {Allende Prieto}, C. and {Kenyon}, S.~J. and {Winget}, D.~E.},
  title   = {{A 12 Minute Orbital Period Detached White Dwarf Eclipsing Binary}},
  journal = {ApJ}, volume = {737}, number = {1}, pages = {L23}, year = {2011},
  doi     = {10.1088/2041-8205/737/1/L23}, eprint = {1107.2389}
}

@ARTICLE{Hermes2012,
  author  = {{Hermes}, J.~J. and {Kilic}, M. and {Brown}, W.~R. and {Winget}, D.~E. and {Allende Prieto}, C. and {Gianninas}, A. and {Mukadam}, A.~S. and {Cabrera-Lavers}, A. and {Kenyon}, S.~J.},
  title   = {{Rapid Orbital Decay in the 12.75-minute Binary White Dwarf J0651+2844}},
  journal = {\apjl},
  volume  = {757},
  number  = {2},
  pages   = {L21},
  year    = {2012},
  month   = {oct},
  doi     = {10.1088/2041-8205/757/2/L21},
}

@article{Peters1964,
  author  = {Peters, P. C.},
  title   = {Gravitational Radiation and the Motion of Two Point Masses},
  journal = {Physical Review},
  volume  = {136},
  number  = {4B},
  pages   = {B1224--B1232},
  year    = {1964},
  doi     = {10.1103/PhysRev.136.B1224}
}

@article{Burdge2020_ZTFJ2243, 
  author  = {{Burdge}, K.~B. and {Coughlin}, M.~W. and {Fuller}, J. and {Kaplan}, D.~L. and {Kulkarni}, S.~R. and {Marsh}, T.~R. and others},
  title   = {{An 8.8 Minute Orbital Period Eclipsing Detached Double White Dwarf Binary}},
  journal = {ApJ}, volume = {905}, number = {1}, pages = {L7}, year = {2020},
  doi     = {10.3847/2041-8213/abca91}, eprint = {2010.03555}
}

@article{Burdge:2019ron,
    author = "Burdge, Kevin B. and others",
    title = "{Orbital Decay in a 20 Minute Orbital Period Detached Binary with a Hydrogen Poor Low Mass White Dwarf}",
    eprint = "1910.11389",
    archivePrefix = "arXiv",
    primaryClass = "astro-ph.SR",
    doi = "10.3847/2041-8213/ab53e5",
    journal = "Astrophys. J. Lett.",
    volume = "886",
    number = "1",
    pages = "L12",
    year = "2019"
}

@ARTICLE{Shah2012,                                       
  author  = {{Shah}, S. and {van der Sluys}, M. and {Nelemans}, G.},
  title   = {{Using electromagnetic observations to aid gravitational-wave
             parameter estimation of compact binaries observed with LISA}},
  journal = {\aap},
  volume  = {544},
  pages   = {A153},
  year    = {2012},
  doi     = {10.1051/0004-6361/201219309},
  eprint  = {1207.6770}
}

@ARTICLE{Shah2013,                                        
  author  = {{Shah}, S. and {Nelemans}, G. and {van der Sluys}, M.},
  title   = {{Using electromagnetic observations to aid gravitational-wave
             parameter estimation of compact binaries observed with LISA. II.
             The effect of knowing the sky position}},
  journal = {\aap},
  volume  = {553},
  pages   = {A82},
  year    = {2013},
  doi     = {10.1051/0004-6361/201321123},
  eprint  = {1303.6116}
}

@ARTICLE{Shah2014b,                                      
  author  = {{Shah}, S. and {Nelemans}, G.},
  title   = {{Constraining Parameters of White-dwarf Binaries Using
             Gravitational-wave and Electromagnetic Observations}},
  journal = {\apj},
  volume  = {790},
  number  = {2},
  pages   = {161},
  year    = {2014},
  doi     = {10.1088/0004-637X/790/2/161},
  eprint  = {1406.3599}
}

@article{Finch:2022prg,
    author = "Finch, Eliot and Bartolucci, Giorgia and Chucherko, Daniel and Patterson, Ben G. and Korol, Valeriya and Klein, Antoine and Bandopadhyay, Diganta and Middleton, Hannah and Moore, Christopher J. and Vecchio, Alberto",
    title = "{Identifying LISA verification binaries among the Galactic population of double white dwarfs}",
    eprint = "2210.10812",
    archivePrefix = "arXiv",
    primaryClass = "astro-ph.SR",
    doi = "10.1093/mnras/stad1288",
    journal = "Mon. Not. Roy. Astron. Soc.",
    volume = "522",
    number = "4",
    pages = "5358--5373",
    year = "2023"
}

@article{Johnson:2021grx,
    author = "Johnson, Peyton T. and Coughlin, Michael W. and Hamilton, Ashlie and Bustamante-Rosell, Mar{\'\i}a Jos{\'e} and Ashton, Gregory and Corey, Samuel and Kupfer, Thomas and Littenberg, Tyson B. and Reed, Draco and Zimmerman, Aaron",
    title = "{Multimessenger parameter inference of gravitational-wave and electromagnetic observations of white dwarf binaries}",
    eprint = "2112.00145",
    archivePrefix = "arXiv",
    primaryClass = "astro-ph.IM",
    doi = "10.1093/mnras/stad2579",
    journal = "Mon. Not. Roy. Astron. Soc.",
    volume = "525",
    number = "3",
    pages = "4121--4128",
    year = "2023"
}

@article{Littenberg:2019mob,
    author = "Littenberg, Tyson B. and Cornish, Neil J.",
    title = "{Prospects for Gravitational Wave Measurement of ZTF J1539+5027}",
    eprint = "1908.00678",
    archivePrefix = "arXiv",
    primaryClass = "astro-ph.IM",
    doi = "10.3847/2041-8213/ab385f",
    journal = "Astrophys. J. Lett.",
    volume = "881",
    number = "2",
    pages = "L43",
    year = "2019"
}

\end{document}